%% file: main.tex
\documentclass[10pt,journal]{IEEEtran}

\usepackage{cite}

\usepackage{amsmath,amssymb,amsfonts}
\usepackage{bm}

\usepackage{algorithmic}
\usepackage{graphicx}
\usepackage{tikz}

\usepackage{textcomp}

\usepackage{array}
\usepackage{booktabs}

\usepackage[none]{hyphenat}
\definecolor{accessblue}{cmyk}{1,0.3,0,0.2}
\definecolor{greycolor}{cmyk}{0,0,0,1}

\providecommand{\PARstart}[2]{\IEEEPARstart{#1}{#2}}

\def\BibTeX{{\rm B\kern-.05em{\sc i\kern-.025em b}\kern-.08em
    T\kern-.1667em\lower.7ex\hbox{E}\kern-.125emX}}

\begin{document}

\title{PLL-Based Power Factor Correction in Grid-Following Inverters:
P--Q Coupling and Performance Analysis}

\author{
Luiz~Fernando~M.~Arruda,
Guilherme~B.~Lemos,
Roberto~F.~Coelho,
and~Denizar~C.~Martins,
\thanks{The authors are with the Department of Electrical Engineering,
Federal University of Santa Catarina, Florianópolis, SC, Brazil.}%
\thanks{This work was supported by the CNPq, the National Council
for Scientific and Technological Development, Brazil, under
Grant 162711/2021-2.}%
\thanks{Corresponding author: Luiz Fernando M. Arruda
(e-mail: luiz.arruda@ieee.org).}%
}

% Preprint identification
%\IEEEspecialpapernotice{Author preprint}

% Running headers
\markboth
{Preprint - Arruda \MakeLowercase{\textit{et al.}}:PLL-Based Power Factor Correction in Grid-Following Inverters:
P--Q Coupling and Performance Analysis}
{Arruda \MakeLowercase{\textit{et al.}}:
PLL-Based Power Factor Correction}

\maketitle

% Abstract and keywords
\input{sections/0_abstract}

% Main text
\input{sections/1_introduction}
\input{sections/2_system}

\input{sections/3_analysis}
\input{sections/4_results}
\input{sections/5_conclusion}

% Acknowledgments
\input{sections/7_acknowledge}

% References
\bibliographystyle{IEEEtran}
\bibliography{bibliography}

% Author biographies
\input{sections/6_biographies}

\end{document}

%% file: sections/0_abstract.tex
\begin{abstract}
This paper presents an extended analysis of a phase-locked loop (PLL)-based power factor correction strategy for single-phase grid-following photovoltaic inverters. The control architecture combines an algebraic angular feedforward term with a closed-loop reactive power controller and an amplitude compensation mechanism that preserves the commanded active current component. A reduced small-signal model is derived to characterize the coupling between active power, reactive power, and angular displacement, establishing an analytical methodology for proportional-integral (PI) controller design based on operating-point-dependent sensitivities and reactive power measurement dynamics. MATLAB/Simulink results demonstrate close agreement between the analytical and switching-model responses at the investigated design operating point. Under active power variations from 3 to 1~kW and reactive load demand variations from 1.2 to 2.4~kvar, the steady-state grid power factor remains above 0.997 after compensation. The analytical DC-link voltage ripple model presents a maximum absolute relative error of 3.1\% under the investigated load variations. The operating-point analysis further reveals the impact of reactive power demand on the electrical requirements of the inverter. As the reactive power demand increases from 1.2 to 2.4~kvar under approximately constant active power generation, the DC-link voltage ripple amplitude increases by 17.7\% and the peak semiconductor current by 14.8\%. These results establish a basis for reactive power controller design and the assessment of electrical requirements associated with angular compensation in grid-following photovoltaic inverters.
\end{abstract}

\begin{IEEEkeywords}
    Grid-following inverter, photovoltaic system, power factor correction, reactive power compensation, power quality.
\end{IEEEkeywords}

%% file: sections/1_introduction.tex
\section{Introduction}\label{sec:introduction}

\PARstart{P}{ower} quality directly affects the efficiency, reliability, and operating cost of electrical networks. One of its main indicators is the power factor (PF), defined as the ratio of active power to apparent power. A low PF requires a higher current to deliver the same active power at a given voltage, which increases conduction losses and may raise operating costs. Power factor correction (PFC) is therefore an effective means of reducing losses and improving power quality. In renewable energy applications, grid-following (GFL) inverters are widely employed to regulate the current injected into the grid while maintaining adequate power quality \cite{facchinello2018inversores,de2018inversor,arruda2025}.

The increasing penetration of distributed photovoltaic (PV) systems has significantly expanded the number of GFL inverters connected to the grid. Although their primary purpose is to inject the active power generated by PV arrays, these inverters can also provide ancillary services such as reactive power compensation, reducing the reactive power supplied by the utility grid without dedicated compensation hardware \cite{arruda2026analise}. This capability creates an opportunity to improve the PF at the point of common coupling (PCC) by leveraging the growing installed base of PV inverters \cite{babu2024smart}. However, since PV generation varies with solar irradiance and temperature, the reactive power capability available at each instant depends on the inverter operating point and its apparent power rating \cite{brito2023sizing}. 

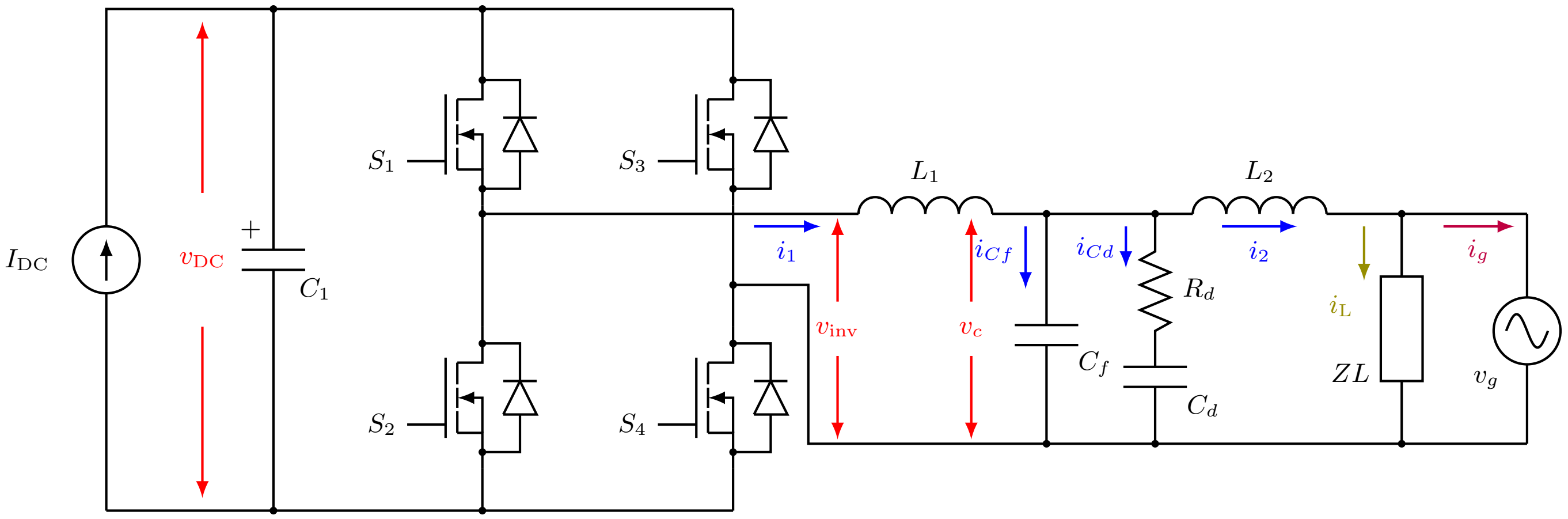
\begin{figure*}[!t]
    \centering
    \resizebox{\textwidth}{!}{%
        \input{figures/Circuit.tex}%
    }
    \par\vspace{-4pt}
    \caption{Single-phase grid-connected inverter with an LCL filter and passive damping branch, based on \cite{arruda2026analise}.}
    \label{fig:system_model}
\end{figure*}

Reactive power compensation in GFL PV inverters has been addressed through phase displacement of the inverter output voltage \cite{hassaine2009}, PLL-less notch filtering of the load current \cite{deo2015}, and passivity-based control \cite{flota2016,reveles2020}. Decoupled active and reactive power control based on synchronous reference frame components has also been investigated for grid voltage regulation in single-phase PV systems \cite{huang2022}.

In \cite{murray2010}, reactive power injection was achieved through algebraic phase and amplitude compensation of the current reference, assuming ideal grid synchronization without a PLL or a local load. The study demonstrated that reactive power injection at constant active power increases the inverter current and the DC-link capacitance required to maintain a specified voltage ripple. Algebraic relationships between active and reactive power and the amplitude and phase of the current reference were also employed in \cite{ahmad2020} to simplify SPWM control. Similarly, \cite{valedsaravi2023} determined the current reference phase angle from photovoltaic active power and local reactive power demand in a three-phase multifunctional inverter. In \cite{chang2014}, closed-loop reactive power regulation was achieved through incremental adjustments of the current reference phase angle using a hysteresis-based controller. Although small-signal modeling was presented, the analysis focused on the inner current control loop rather than the angular reactive power control loop.

In \cite{rashid2023}, an angle computed from the PF reference was added to the PLL output to rotate the frame in which the measured load current is decomposed, thereby imposing the grid PF in open loop, potentially requiring the inverter to absorb active power. This approach was subsequently extended in \cite{iqbal2025} to conventional STATCOMs through open- and closed-loop phase and amplitude modulation strategies for grid-side PF regulation and bus voltage correction. However, the compensator operates with approximately zero active power, and its feedback controller regulates the grid-side PF rather than the inverter reactive power.

The addition of a closed-loop angular correction to the SOGI-PLL output was previously presented by the authors in \cite{arruda2025}. Subsequently, \cite{li2026} employed a similar phase compensation architecture in which a PI controller directly processes the reactive power error. However, the investigation focused on suppressing the inherent reactive power injection of the inverter under a zero reactive power reference, without addressing local reactive power demand compensation or establishing an analytical design methodology for the angular reactive power control loop.

Regarding the electrical consequences of reactive power compensation, \cite{song2022reactive} investigated RL load compensation in single-phase PV systems using the reactive component of the measured load current as the current reference. Experimental results demonstrated that reactive power compensation increases the double-line-frequency DC-link voltage ripple and grid current distortion. Complementary investigations on DC-link voltage ripple modeling and active ripple filtering were presented in \cite{vujacic2017,sharma2024}.

Regarding measurement dynamics, \cite{xiao2016} demonstrated that delays associated with reactive current detection can significantly affect the dynamic performance and stability margins of single-phase grid-connected inverters, highlighting the importance of accounting for measurement dynamics in reactive power compensation strategies.

Although the reviewed studies address angular compensation, reactive power regulation, and the associated electrical requirements, none of them establishes an integrated analytical methodology for angular reactive power controller design that combines algebraic angular feedforward, closed-loop reactive power regulation, operating-point-dependent small-signal modeling of the relationship between active power, reactive power, and angular displacement, and reactive power measurement dynamics.

In the authors' previous work \cite{arruda2025}, the grid-side PF was regulated in closed loop: the measured PF error was processed through a proportional-integral (PI) controller, saturation, inverse cosine mapping, and sign selection to generate an angular correction added to the SOGI-PLL output reference. The resulting effects on inverter current, low-frequency DC-link voltage ripple, capacitor sizing, and current harmonic distortion were assessed at a single operating point. However, the dynamic relationship between active power, reactive power, and angular displacement was not explicitly modeled, and an analytical methodology for designing the angular compensation controller was not established. In the present work, the original PF control loop is reformulated by combining an algebraic angular feedforward term with a closed-loop reactive power controller. The resulting angular correction is applied to the current reference of the PLL-synchronized inverter, together with an amplitude correction that preserves the commanded active current component.

This paper extends the previous investigation beyond the original power factor regulation strategy by establishing an analytical framework for angular reactive power control and its associated electrical requirements, considering independent variations in photovoltaic active power generation and local reactive power demand. The main contributions are: (i) the reformulation of the angular compensator through algebraic feedforward and closed-loop reactive power control, including amplitude compensation to preserve the commanded active current component; (ii) the development of a reduced small-signal model characterizing the operating-point-dependent relationship between active power, reactive power, and angular displacement; (iii) the establishment of an analytical methodology for reactive power controller design incorporating angular sensitivity and reactive power measurement dynamics, including explicit expressions for controller gain determination and the closed-loop transfer function accounting for both feedforward and feedback contributions; and (iv) the extension of the electrical operating-point analysis through independent variations in active power generation and reactive power demand, including quantitative validation of the DC-link voltage ripple model and assessment of semiconductor electrical stress. The proposed analytical framework and control strategy are evaluated through switching simulations under independent variations in active power generation and local load demand.

The remainder of this paper is organized as follows. Section~\ref{sec:system} describes the system configuration and the PFC strategy. Section~\ref{sec:operating_analysis} presents the control architecture, small-signal modeling, reactive power controller design, and operating-point analysis. Section~\ref{sec:results} discusses the simulation results, and Section~\ref{sec:conclusion} concludes the paper.

%% file: figures/Circuit.tex
\begin{tikzpicture}[scale=0.85,transform shape,>=latex,line width=0.7pt,font=\small]

% DC current source and rails
\draw (0,0) -- (0,2.6);
\draw (0,3.4) -- (0,6) -- (7.5,6);
\draw (0,0) -- (7.5,0);
\draw (0,3) circle (0.4);
\draw[->] (0,2.75) -- (0,3.25);
\node[left] at (-0.55,3) {$I_{\mathrm{DC}}$};

% DC link capacitor
\draw (2,6) -- (2,3.12);
\draw (1.62,3.12) -- (2.38,3.12);
\draw (1.62,2.88) -- (2.38,2.88);
\draw (2,2.88) -- (2,0);
\node at (1.73,3.36) {$+$};
\node[right] at (2.18,2.65) {$C_1$};
\fill (2,6) circle (1.3pt);
\fill (2,0) circle (1.3pt);
\draw[red,->] (1.15,3.8) -- (1.15,5.85);
\draw[red,->] (1.15,2.2) -- (1.15,0.15);
\node[red] at (1.15,3) {$v_{\mathrm{DC}}$};

% MOSFET S1 and antiparallel diode
\draw (4.500,5.350) -- (4.500,4.920) -- (4.200,4.920);
\draw (4.200,4.080) -- (4.500,4.080) -- (4.500,3.650);
\draw (4.200,4.920) -- (4.200,4.660);
\draw (4.200,4.620) -- (4.200,4.380);
\draw (4.200,4.340) -- (4.200,4.080);
\draw (4.060,4.020) -- (4.060,4.980);
\draw (3.600,4.180) -- (4.060,4.180);
\draw[->] (4.500,4.080) -- (4.500,4.500) -- (4.200,4.500);
\draw (4.500,5.150) -- (4.950,5.150) -- (4.950,4.700);
\draw (4.500,3.850) -- (4.950,3.850) -- (4.950,4.300);
\draw (4.750,4.300) -- (5.150,4.300) -- (4.950,4.700) -- (4.750,4.300);
\draw (4.750,4.700) -- (5.150,4.700);
\fill (4.500,5.150) circle (1.3pt);
\fill (4.500,3.850) circle (1.3pt);
\node[left] at (3.600,4.180) {$S_1$};

% MOSFET S2 and antiparallel diode
\draw (4.500,2.200) -- (4.500,1.770) -- (4.200,1.770);
\draw (4.200,0.930) -- (4.500,0.930) -- (4.500,0.500);
\draw (4.200,1.770) -- (4.200,1.510);
\draw (4.200,1.470) -- (4.200,1.230);
\draw (4.200,1.190) -- (4.200,0.930);
\draw (4.060,0.870) -- (4.060,1.830);
\draw (3.600,1.030) -- (4.060,1.030);
\draw[->] (4.500,0.930) -- (4.500,1.350) -- (4.200,1.350);
\draw (4.500,2.000) -- (4.950,2.000) -- (4.950,1.550);
\draw (4.500,0.700) -- (4.950,0.700) -- (4.950,1.150);
\draw (4.750,1.150) -- (5.150,1.150) -- (4.950,1.550) -- (4.750,1.150);
\draw (4.750,1.550) -- (5.150,1.550);
\fill (4.500,2.000) circle (1.3pt);
\fill (4.500,0.700) circle (1.3pt);
\node[left] at (3.600,1.030) {$S_2$};

% MOSFET S3 and antiparallel diode
\draw (7.500,5.350) -- (7.500,4.920) -- (7.200,4.920);
\draw (7.200,4.080) -- (7.500,4.080) -- (7.500,3.650);
\draw (7.200,4.920) -- (7.200,4.660);
\draw (7.200,4.620) -- (7.200,4.380);
\draw (7.200,4.340) -- (7.200,4.080);
\draw (7.060,4.020) -- (7.060,4.980);
\draw (6.600,4.180) -- (7.060,4.180);
\draw[->] (7.500,4.080) -- (7.500,4.500) -- (7.200,4.500);
\draw (7.500,5.150) -- (7.950,5.150) -- (7.950,4.700);
\draw (7.500,3.850) -- (7.950,3.850) -- (7.950,4.300);
\draw (7.750,4.300) -- (8.150,4.300) -- (7.950,4.700) -- (7.750,4.300);
\draw (7.750,4.700) -- (8.150,4.700);
\fill (7.500,5.150) circle (1.3pt);
\fill (7.500,3.850) circle (1.3pt);
\node[left] at (6.600,4.180) {$S_3$};

% MOSFET S4 and antiparallel diode
\draw (7.500,2.200) -- (7.500,1.770) -- (7.200,1.770);
\draw (7.200,0.930) -- (7.500,0.930) -- (7.500,0.500);
\draw (7.200,1.770) -- (7.200,1.510);
\draw (7.200,1.470) -- (7.200,1.230);
\draw (7.200,1.190) -- (7.200,0.930);
\draw (7.060,0.870) -- (7.060,1.830);
\draw (6.600,1.030) -- (7.060,1.030);
\draw[->] (7.500,0.930) -- (7.500,1.350) -- (7.200,1.350);
\draw (7.500,2.000) -- (7.950,2.000) -- (7.950,1.550);
\draw (7.500,0.700) -- (7.950,0.700) -- (7.950,1.150);
\draw (7.750,1.150) -- (8.150,1.150) -- (7.950,1.550) -- (7.750,1.150);
\draw (7.750,1.550) -- (8.150,1.550);
\fill (7.500,2.000) circle (1.3pt);
\fill (7.500,0.700) circle (1.3pt);
\node[left] at (6.600,1.030) {$S_4$};

% Bridge wiring
\draw (4.5,6) -- (4.5,5.35);
\draw (7.5,6) -- (7.5,5.35);
\draw (4.5,3.65) -- (4.5,2.2);
\draw (7.5,3.65) -- (7.5,2.2);
\draw (4.5,0.5) -- (4.5,0);
\draw (7.5,0.5) -- (7.5,0);
\fill (4.5,6) circle (1.3pt);
\fill (4.5,0) circle (1.3pt);
\fill (4.5,3.55) circle (1.3pt);
\fill (7.5,2.7) circle (1.3pt);

% AC terminals (crossing without junction)
\draw (4.5,3.55) -- (9,3.55);
\draw (7.5,2.7) -- (8.4,2.7) -- (8.4,0.8) -- (17,0.8);

% L1
\draw (9,3.55) arc[start angle=180,end angle=0,radius=0.2];
\draw (9.4,3.55) arc[start angle=180,end angle=0,radius=0.2];
\draw (9.8,3.55) arc[start angle=180,end angle=0,radius=0.2];
\draw (10.2,3.55) arc[start angle=180,end angle=0,radius=0.2];
\draw (10.6,3.55) -- (13,3.55);
\node[above] at (9.8,3.8) {$L_1$};
\draw[blue,->] (7.75,3.4) -- (8.55,3.4);
\node[blue] at (8.15,3.1) {$i_1$};
\draw[red,->] (8.75,2.5) -- (8.75,3.5);
\draw[red,->] (8.75,1.85) -- (8.75,0.85);
\node[red] at (8.75,2.17) {$v_{\mathrm{inv}}$};

% Filter capacitor
\draw (11.25,3.55) -- (11.25,2.22);
\draw (10.87,2.22) -- (11.63,2.22);
\draw (10.87,1.98) -- (11.63,1.98);
\draw (11.25,1.98) -- (11.25,0.8);
\node[right] at (11.5,1.75) {$C_f$};
\draw[blue,->] (11,3.4) -- (11,2.65);
\node[blue,left] at (11,3.1) {$i_{Cf}$};
\draw[red,->] (10.35,2.5) -- (10.35,3.5);
\draw[red,->] (10.35,1.85) -- (10.35,0.85);
\node[red] at (10.35,2.17) {$v_c$};

% Passive damping branch
\draw (12.55,3.55) -- (12.55,3.1) -- (12.37,3) -- (12.73,2.85) -- (12.37,2.7) -- (12.73,2.55) -- (12.37,2.4) -- (12.73,2.25) -- (12.55,2.15) -- (12.55,1.72);
\node[right] at (12.75,2.65) {$R_d$};
\draw (12.17,1.72) -- (12.93,1.72);
\draw (12.17,1.48) -- (12.93,1.48);
\draw (12.55,1.48) -- (12.55,0.8);
\node[right] at (12.8,1.25) {$C_d$};
\draw[blue,->] (12.2,3.4) -- (12.2,2.9);
\node[blue,left] at (12.2,3.15) {$i_{Cd}$};

% L2
\draw (13,3.55) arc[start angle=180,end angle=0,radius=0.2];
\draw (13.4,3.55) arc[start angle=180,end angle=0,radius=0.2];
\draw (13.8,3.55) arc[start angle=180,end angle=0,radius=0.2];
\draw (14.2,3.55) arc[start angle=180,end angle=0,radius=0.2];
\draw (14.6,3.55) -- (17,3.55);
\node[above] at (13.8,3.8) {$L_2$};
\draw[blue,->] (13.35,3.4) -- (14.25,3.4);
\node[blue] at (13.8,3.1) {$i_2$};

% Local load
\draw (15.5,3.55) -- (15.5,2.8);
\draw (15.25,1.55) rectangle (15.75,2.8);
\draw (15.5,1.55) -- (15.5,0.8);
\node[left] at (15.25,1.65) {$ZL$};
\draw[olive,->] (15.05,3.4) -- (15.05,2.75);
\node[olive,left] at (15.05,2.45) {$i_{\mathrm{L}}$};

% Grid voltage source
\draw (17,3.55) -- (17,2.55);
\draw (17,2.15) circle (0.4);
\draw (17,1.75) -- (17,0.8);
\draw (16.75,2.15) sin (16.875,2.35) cos (17,2.15) sin (17.125,1.95) cos (17.25,2.15);
\node[below left] at (16.8,1.8) {$v_g$};
\draw[purple,->] (16,3.4) -- (16.85,3.4);
\node[purple] at (16.42,3.1) {$i_g$};

% Junctions
\fill (11.25,3.55) circle (1.3pt);
\fill (11.25,0.8) circle (1.3pt);
\fill (12.55,3.55) circle (1.3pt);
\fill (12.55,0.8) circle (1.3pt);
\fill (15.5,3.55) circle (1.3pt);
\fill (15.5,0.8) circle (1.3pt);

\end{tikzpicture}

%% file: sections/2_system.tex
\section{System Configuration and PLL-Based Power Factor Correction}\label{sec:system}

\subsection{System Configuration}

The investigated system consists of a two-stage PV conversion structure connected to a single-phase utility grid, following the arrangement previously presented in \cite{arruda2025}. The first conversion stage employs a DC--DC boost converter responsible for processing the power extracted from the photovoltaic array through maximum power point tracking (MPPT). In Fig.~\ref{fig:system_model}, the photovoltaic array and boost converter are represented by an equivalent current source $I_{\mathrm{DC}}$, which supplies power to the DC link, whose instantaneous voltage is denoted by $v_{\mathrm{DC}}$. The second stage consists of a single-phase full-bridge GFL PV inverter composed of four power switches, $S_1$--$S_4$, and connected to the PCC through an LCL filter. An inductive RL load, represented by the impedance $Z_L$, is connected locally at the PCC, creating a reactive power demand that can be partially or fully supplied by the inverter instead of the utility grid. The inverter operates as a grid-synchronized current-controlled converter, while the utility grid establishes the AC voltage and frequency.

\begin{figure*}[!t]
    \centering
    \resizebox{\textwidth}{!}{%
        \input{figures/SOGI_PLL.tex}
    }
    \par\vspace{-4pt}
    \caption{SOGI-PLL synchronization with feedforward and feedback angular power factor compensation, adapted from \cite{arruda2025}.}
    \label{fig:angular_compensator}
\end{figure*}
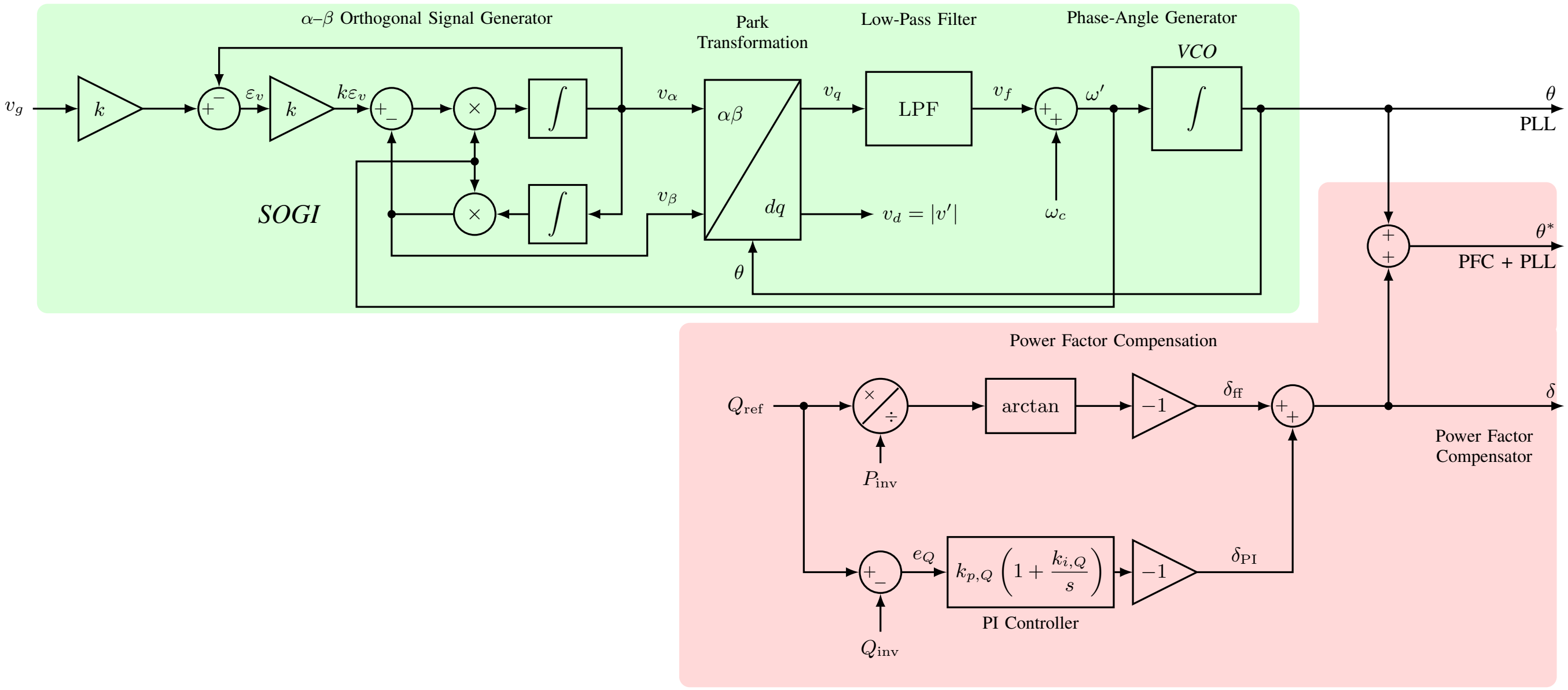

Considering the current directions adopted at the PCC, the grid current $i_g(t)$ is determined by the difference between the current supplied by the inverter $i_2(t)$ and the current flowing through the local load $i_{\mathrm{L}}(t)$, as expressed by
\begin{align}\label{eq:current_pcc}
    i_g(t)=i_2(t) - i_{\mathrm{L}}(t).
\end{align}

Neglecting losses between the measurement points, the corresponding active and reactive power balances are given by
\begin{align}\label{eq:power_balance}
    P_g &= P_{\mathrm{inv}} - P_L,\\
    Q_g &= Q_{\mathrm{inv}} - Q_L,
\end{align}

\noindent where the subscripts $g$, $L$, and $\mathrm{inv}$ denote the grid, local load, and inverter, respectively. Positive $P_g$ and $Q_g$ represent the net active and reactive power exported to the utility grid, whereas positive $P_{\mathrm{inv}}$ and $Q_{\mathrm{inv}}$ represent active and reactive power supplied by the inverter at the PCC. Similarly, positive $P_L$ and $Q_L$ represent active and reactive power absorbed by the local load. Under this convention, unity displacement power factor at the grid interface requires $Q_g=0$, provided that the grid exchanges nonzero active power. This condition is achieved when the reactive power supplied by the inverter matches the reactive power demanded by the local load.

\subsection{Grid-Side LCL Filter Model}

The grid-side converter is connected to the PCC through an LCL filter intended to attenuate high-frequency switching components. The model presented in \cite{arruda2026analise} includes an inverter-side inductance $L_1$, a grid-side inductance $L_2$, a filter capacitor $C_f$, and an additional damping branch composed of a resistor $R_d$ in series with a capacitor $C_d$. Considering the circuit illustrated in Fig.~\ref{fig:system_model}, the filter dynamics can be expressed as
\begin{align}\label{eq:lcl_model}
    L_1\frac{di_1}{dt} &= v_{\mathrm{inv}}-v_c,\\
    L_2\frac{di_2}{dt} &= v_c-v_g,\\
    i_1-i_2 &= C_f\frac{dv_c}{dt}+i_{Cd},\\
    v_c &= R_d i_{Cd}+v_{Cd},\\
    i_{Cd} &= C_d\frac{dv_{Cd}}{dt},
\end{align}

\noindent where $i_1$ and $i_2$ represent the inverter-side and grid-side filter currents, respectively, $v_{\mathrm{inv}}$ is the voltage synthesized by the switching bridge, $v_c$ is the filter capacitor voltage, $v_g$ is the grid voltage, $v_{Cd}$ is the damping capacitor voltage, and $i_{Cf}$ and $i_{Cd}$ are the filter capacitor current and damping branch current, respectively.

For fundamental-frequency analysis, and assuming that the grid frequency is sufficiently lower than the filter resonance frequency, the capacitive branches may be neglected as a first approximation. Under this assumption, the equivalent series inductance and reactance are given by
\begin{align}\label{eq:equivalent_lcl}
    L_{\mathrm{eq}} &= L_1+L_2,\\
    X_{\mathrm{eq}} &= \omega L_{\mathrm{eq}},
\end{align}

\noindent where $\omega$ is the grid angular frequency. This approximation is useful for examining the fundamental-frequency electrical interface, but it does not describe the complete relationship, mediated by the current controller, between the angular correction and the reactive power delivered by the GFL inverter.

\subsection{SOGI-PLL and Angular Power Factor Compensation}

Grid synchronization is obtained through a second-order generalized integrator phase-locked loop (SOGI-PLL), which processes the measured grid voltage and generates two orthogonal components, $v_\alpha$ and $v_\beta$. These signals are transformed into a synchronous reference frame, and the resulting phase error is processed by the PLL controller to estimate the grid angular frequency and phase. The estimated angle, denoted by $\theta$, provides the synchronization reference used by the grid-following current controller.

As illustrated in Fig.~\ref{fig:angular_compensator}, the compensation mechanism is implemented downstream of the SOGI-PLL. The power factor compensator combines an algebraic feedforward term with a closed-loop reactive power controller to generate the angular correction $\delta$.

The feedforward term is computed directly from the reactive power reference and the measured active power, as given by
\begin{align}\label{eq:angular_feedforward}
    \delta_{\mathrm{ff}}(t) &= -\arctan\left( \frac{Q_{\mathrm{ref}}(t)} {P_{\mathrm{inv}}(t)} \right),
\end{align}

\noindent where $Q_{\mathrm{ref}}$ is the desired reactive power reference and $P_{\mathrm{inv}}$ is the measured active power delivered by the inverter. To achieve unity displacement power factor at the grid interface, the reactive power reference is defined as $Q_{\mathrm{ref}} = Q_L$, such that the inverter compensates for the reactive power demanded by the local load. The feedforward expression is defined for positive active power generation ($P_{\mathrm{inv}}>0$) and establishes the angular displacement required to achieve the specified reactive power reference under ideal current-tracking conditions.

To compensate for deviations from the ideal relationship, a PI controller processes the reactive power error, defined as
\begin{align}\label{eq:reactive_power_error}
    e_Q(t)=Q_{\mathrm{ref}}(t)-Q_{\mathrm{inv}}(t),
\end{align}

\noindent where $Q_{\mathrm{inv}}$ is the measured reactive power delivered by the inverter.

\begin{figure*}[!hbt]
    \centering
    \resizebox{\textwidth}{!}{%
        \input{figures/Control.tex}
    }
    \par\vspace{-4pt}
    \caption{Grid-following inverter control architecture with the proposed current reference compensation strategy.}
    \label{fig:control_strategy}
\end{figure*}
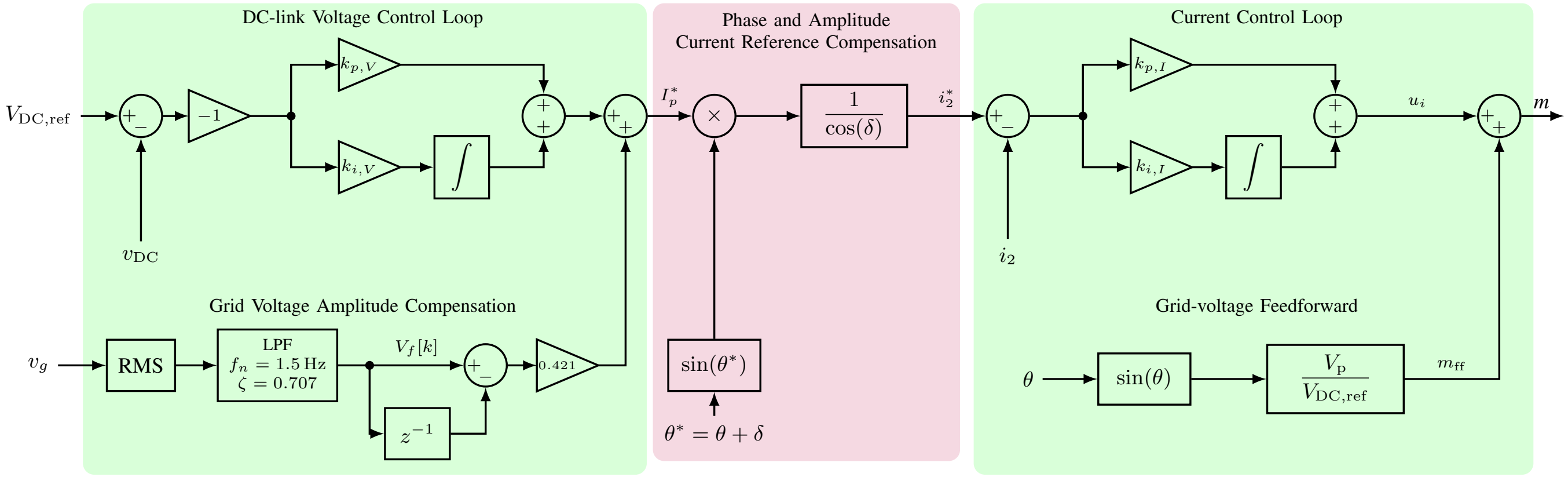

The PI controller is implemented in its ideal form, and its angular correction is expressed as
\begin{align}\label{eq:angular_feedback}
    \delta_{\mathrm{PI}}(t) &= -k_{p,Q}\left[ e_Q(t)+k_{i,Q}\int_0^t e_Q(\tau)\,d\tau \right],
\end{align}

\noindent where $k_{p,Q}$ and $k_{i,Q}$ are the proportional and integral gains of the reactive power controller, respectively. The negative sign accounts for the negative sensitivity of reactive power to angular displacement at constant positive active power.

The resulting angular correction is obtained by combining the feedforward and feedback contributions,
\begin{align}\label{eq:angular_controller}
    \delta(t) &= \delta_{\mathrm{ff}}(t)+\delta_{\mathrm{PI}}(t).
\end{align}

Following the convention of Section~\ref{sec:system}-A, positive $Q_{\mathrm{ref}}$ corresponds to reactive power supplied by the inverter to the PCC, which requires a lagging current and, therefore, a negative angular displacement.

The resulting reference angle is 
\begin{align}\label{eq:corrected_angle}
    \theta^{*}(t)=\theta(t)+\delta(t),
\end{align}

\noindent and the commanded inverter current is
\begin{align}\label{eq:current_reference}
    i_{2}^{*}(t)=\frac{I_{p}^{*}(t)}{\cos\delta(t)}\sin\left(\theta^{*}(t)\right),
\end{align}

\noindent where $I_{p}^{*}$ represents the active current amplitude obtained from the DC-link voltage controller and grid-voltage amplitude compensation. The factor $1/\cos\delta$ preserves the commanded active current component despite the angular displacement.

%% file: figures/SOGI_PLL.tex
\begin{tikzpicture}[
    scale=0.85,
    transform shape,
    >=latex,
    line width=0.7pt,
    font=\small,
    block/.style={
        draw,
        rectangle,
        minimum width=1.2cm,
        minimum height=0.85cm,
        align=center,
        inner sep=3pt
    },
    sum/.style={
        draw,
        circle,
        minimum size=0.65cm,
        inner sep=0pt
    },
    junction/.style={
        circle,
        fill,
        inner sep=1.3pt
    },
    regiontitle/.style={
        font=\footnotesize,
        align=center
    }
]

% ==================================================
% BACKGROUND REGIONS
% ==================================================

% SOGI
\fill[green!15,rounded corners=4pt]
    (0,-3.2) rectangle (19.757476,1.64);

% Park transformation

% Low-pass filter

% Phase-angle generator

% Power factor compensation
\fill[red!15,rounded corners=4pt]
    (10.05,-9.05) rectangle (23.782665,-3.35);

% Phase compensation
\fill[red!15,rounded corners=4pt]
    (20.05,-3.55) rectangle (23.782665,-1.15);

% ==================================================
% REGION TITLES
% ==================================================

\node[regiontitle] at (6.1,1.40)
    {$\alpha$--$\beta$ Orthogonal Signal Generator};

\node[regiontitle] at (11.2,1.20)
    {Park\\Transformation};

\node[regiontitle] at (13.8,1.40)
    {Low-Pass Filter};

\node[regiontitle] at (17.45,1.40)
    {Phase-Angle Generator};

\node[regiontitle] at (16.85,-3.65)
    {Power Factor Compensation};

% ==================================================
% GRID VOLTAGE INPUT
% ==================================================

\node[align=center] (vg) at (-0.35,0)
    {$v_g$};

% Input gain

\draw
    (0.65,-0.50) --
    (0.65,0.50) --
    (1.65,0) -- cycle;

\node at (0.98,0) {$k$};

\draw[->]
    (vg.east) -- (0.65,0);

% ==================================================
% SOGI - INPUT ERROR
% ==================================================

\node[sum] (sumSOGI) at (2.85,0) {};

\node[font=\scriptsize]
    at (2.68,0) {$+$};

\node[font=\scriptsize]
    at (2.85,0.17) {$-$};

\draw[->]
    (1.65,0) -- (sumSOGI.west);

% ==================================================
% SOGI - PROPORTIONAL GAIN
% ==================================================

\draw
    (3.65,-0.50) --
    (3.65,0.50) --
    (4.65,0) -- cycle;

\node at (3.98,0) {$k$};

\draw[->]
    (sumSOGI.east) --
    node[above] {$\varepsilon_v$}
    (3.65,0);

% ==================================================
% SOGI - SECOND SUMMATION
% ==================================================

\node[sum] (sumAlpha) at (5.55,0) {};

\node[font=\scriptsize]
    at (5.38,0) {$+$};

\node[font=\scriptsize]
    at (5.55,-0.17) {$-$};

\draw[->]
    (4.65,0) --
    node[above] {$k\varepsilon_v$}
    (sumAlpha.west);

% ==================================================
% SOGI - ALPHA CHANNEL
% ==================================================

\node[sum] (multAlpha) at (6.85,0)
    {$\times$};

\draw[->]
    (sumAlpha.east) -- (multAlpha.west);

\node[
    block,
    minimum width=0.9cm,
    minimum height=0.9cm
]
    (intAlpha) at (8.15,0)
    {$\displaystyle\int$};

\draw[->]
    (multAlpha.east) -- (intAlpha.west);

% Alpha output junction

\coordinate (alphaSplit) at (9.15,0);

\draw
    (intAlpha.east) -- (alphaSplit);

\node[junction] at (alphaSplit) {};

% ==================================================
% SOGI - BETA CHANNEL
% ==================================================

\node[
    block,
    minimum width=0.9cm,
    minimum height=0.9cm
]
    (intBeta) at (8.15,-1.65)
    {$\displaystyle\int$};

\node[sum] (multBeta) at (6.85,-1.65)
    {$\times$};

% Alpha signal to beta integrator

\draw[->]
    (alphaSplit) |- (intBeta.east);

% Beta integrator output to multiplier

\draw[->]
    (intBeta.west) -- (multBeta.east);

% Beta output junction

\coordinate (betaSplit) at (5.55,-1.65);

\draw
    (multBeta.west) -- (betaSplit);

\node[junction] at (betaSplit) {};

% Beta feedback

\draw[->]
    (betaSplit) -- (sumAlpha.south);

% ==================================================
% SOGI - ALPHA FEEDBACK
% ==================================================

\draw[->]
    (alphaSplit) --
    (9.15,0.95) --
    (2.85,0.95) --
    (sumSOGI.north);

\node[font=\large] at (3.95,-1.65)
    {\textit{SOGI}};

% ==================================================
% PARK TRANSFORMATION
% ==================================================

\draw
    (10.45,-2.05)
    rectangle
    (11.95,0.45);

% Diagonal division

\draw
    (10.45,-2.05) --
    (11.95,0.45);

\node at (10.85,-0.10)
    {$\alpha\beta$};

\node at (11.55,-1.55)
    {$dq$};

% Alpha input

\draw[->]
    (alphaSplit) --
    node[above,pos=0.56] {$v_{\alpha}$}
    (10.45,0);

% Beta input

\draw[->]
    (betaSplit) --
    (5.55,-2.30) --
    (9.55,-2.30) --
    (9.55,-1.65) --
    node[above,pos=0.36] {$v_{\beta}$}
    (10.45,-1.65);

% ==================================================
% LOW-PASS FILTER
% ==================================================

\node[
    block,
    minimum width=1.65cm,
    minimum height=1.15cm
]
    (LPF) at (13.80,0)
    {$\mathrm{LPF}$};

% Quadrature voltage

\draw[->]
    (11.95,0) --
    node[above] {$v_q$}
    (LPF.west);

% Direct voltage output

\draw[->]
    (11.95,-1.65) --
    (13.10,-1.65)
    node[right] {$v_d=|v'|$};

% ==================================================
% PHASE-ANGLE GENERATOR
% ==================================================

\node[sum] (sumOmega) at (15.95,0) {};

\node[font=\scriptsize]
    at (15.78,0) {$+$};

\node[font=\scriptsize]
    at (15.95,-0.17) {$+$};

% Filtered quadrature voltage

\draw[->]
    (LPF.east) --
    node[above] {$v_f$}
    (sumOmega.west);

% Nominal angular frequency

\node (omegaC) at (15.95,-1.65)
    {$\omega_c$};

\draw[->]
    (omegaC.north) -- (sumOmega.south);

% Frequency junction

\coordinate (omegaSplit) at (16.85,0);

\draw
    (sumOmega.east) --
    node[above] {$\omega'$}
    (omegaSplit);

\node[junction] at (omegaSplit) {};

% ==================================================
% VOLTAGE-CONTROLLED OSCILLATOR
% ==================================================

\node[
    block,
    minimum width=1.40cm,
    minimum height=1.30cm
]
    (VCO) at (18.15,0)
    {$\displaystyle\int$};

\node[above] at (VCO.north)
    {\textit{VCO}};

\draw[->]
    (omegaSplit) -- (VCO.west);

% PLL phase junction

\coordinate (thetaSplit) at (19.15,0);

\draw
    (VCO.east) -- (thetaSplit);

\node[junction] at (thetaSplit) {};

% ==================================================
% PLL PHASE OUTPUT
% ==================================================

\coordinate (thetaPFC) at (21.15,0);

\draw
    (thetaSplit) -- (thetaPFC);

\node[junction] at (thetaPFC) {};

\draw[->]
    (thetaPFC) --
    (23.90,0)
    node[above left] {$\theta$}
    node[below left] {PLL};

% ==================================================
% PLL PHASE FEEDBACK TO PARK TRANSFORMATION
% ==================================================

\draw[->]
    (thetaSplit) --
    (19.15,-2.90) --
    (11.20,-2.90) --
    (11.20,-2.05);

\node[left] at (11.20,-2.55)
    {$\theta$};

% ==================================================
% FREQUENCY FEEDBACK TO SOGI
% ==================================================

\coordinate (omegaReturn) at (6.85,-3.10);
\coordinate (omegaBranch) at (6.85,-0.825);

\draw
    (omegaSplit) --
    (16.85,-3.10) --
    (omegaReturn) --
    (5.00,-3.10) --
    (5.00,-0.825) --
    (omegaBranch);

\node[junction] at (omegaBranch) {};

% Frequency input to alpha multiplier

\draw[->]
    (omegaBranch) -- (multAlpha.south);

% Frequency input to beta multiplier

\draw[->]
    (omegaBranch) -- (multBeta.north);

% ==================================================
% REACTIVE POWER REFERENCE
% ==================================================

\node (Qref) at (11.10,-4.65)
    {$Q_{\mathrm{ref}}$};

\coordinate (QrefSplit) at (12.00,-4.65);

\draw
    (Qref.east) -- (QrefSplit);

\node[junction] at (QrefSplit) {};

% ==================================================
% ANGULAR FEEDFORWARD - DIVISION
% ==================================================

\node[
    sum,
    minimum size=0.85cm
]
    (division) at (13.20,-4.65) {};

\node[font=\scriptsize]
    at (13.03,-4.48) {$\times$};

\node[font=\scriptsize]
    at (13.37,-4.82) {$\div$};

\draw
    (12.92,-4.93) --
    (13.48,-4.37);

\draw[->]
    (QrefSplit) -- (division.west);

% ==================================================
% INVERTER ACTIVE POWER
% ==================================================

\node (Pinv) at (13.20,-5.80)
    {$P_{\mathrm{inv}}$};

\draw[->]
    (Pinv.north) -- (division.south);

% ==================================================
% INVERSE TANGENT
% ==================================================

\node[
    block,
    minimum width=1.40cm
]
    (atan) at (15.55,-4.65)
    {$\arctan$};

\draw[->]
    (division.east) -- (atan.west);

% ==================================================
% FEEDFORWARD NEGATIVE GAIN
% ==================================================

\draw
    (17.15,-5.15) --
    (17.15,-4.15) --
    (18.15,-4.65) -- cycle;

\node at (17.48,-4.65)
    {$-1$};

\draw[->]
    (atan.east) -- (17.15,-4.65);

% ==================================================
% REACTIVE POWER FEEDBACK - ERROR
% ==================================================

\node[sum] (sumQ) at (13.20,-7.25) {};

\node[font=\scriptsize]
    at (13.03,-7.25) {$+$};

\node[font=\scriptsize]
    at (13.20,-7.42) {$-$};

% Reactive power reference branch

\draw[->]
    (QrefSplit) --
    (12.00,-7.25) --
    (sumQ.west);

% Measured inverter reactive power

\node (Qinv) at (13.20,-8.45)
    {$Q_{\mathrm{inv}}$};

\draw[->]
    (Qinv.north) -- (sumQ.south);

% ==================================================
% REACTIVE POWER PI CONTROLLER - IDEAL FORM
% ==================================================

\node[
    block,
    minimum width=2.60cm,
    minimum height=1.10cm
]
    (PIQ) at (15.55,-7.25)
    {$\displaystyle
        k_{p,Q}
        \left(1+\frac{k_{i,Q}}{s}\right)
    $};

\draw[->]
    (sumQ.east) --
    node[above] {$e_Q$}
    (PIQ.west);

\node[below,font=\footnotesize]
    at (PIQ.south)
    {PI Controller};

% ==================================================
% FEEDBACK NEGATIVE GAIN
% ==================================================

\draw
    (17.15,-7.75) --
    (17.15,-6.75) --
    (18.15,-7.25) -- cycle;

\node at (17.48,-7.25)
    {$-1$};

\draw[->]
    (PIQ.east) -- (17.15,-7.25);

% ==================================================
% FEEDFORWARD AND FEEDBACK SUMMATION
% ==================================================

\node[sum] (sumDelta) at (19.65,-4.65) {};

\node[font=\scriptsize]
    at (19.48,-4.65) {$+$};

\node[font=\scriptsize]
    at (19.65,-4.82) {$+$};

% Angular feedforward contribution

\draw[->]
    (18.15,-4.65) --
    node[above] {$\delta_{\mathrm{ff}}$}
    (sumDelta.west);

% Angular feedback contribution

\draw[->]
    (18.15,-7.25) --
    node[above] {$\delta_{\mathrm{PI}}$}
    (19.65,-7.25) --
    (sumDelta.south);

% ==================================================
% ANGULAR COMPENSATION OUTPUT
% ==================================================

\coordinate (deltaSplit) at (21.15,-4.65);

\draw
    (sumDelta.east) -- (deltaSplit);

\node[junction] at (deltaSplit) {};

\draw[->]
    (deltaSplit) --
    (23.90,-4.65)
    node[above left] {$\delta$};

\node[align=center,font=\footnotesize]
    at (22.65,-5.30)
    {Power Factor\\Compensator};

% ==================================================
% PHASE COMPENSATION SUMMATION
% ==================================================

\node[sum] (sumTheta) at (21.15,-2.15) {};

\node[font=\scriptsize]
    at (21.15,-1.98) {$+$};

\node[font=\scriptsize]
    at (21.15,-2.32) {$+$};

% Original PLL phase

\draw[->]
    (thetaPFC) -- (sumTheta.north);

% Compensation angle

\draw[->]
    (deltaSplit) -- (sumTheta.south);

% ==================================================
% COMPENSATED PLL PHASE OUTPUT
% ==================================================

\draw[->]
    (sumTheta.east) --
    (23.90,-2.15)
    node[above left] {$\theta^*$}
    node[below left] {PFC + PLL};

\end{tikzpicture}

%% file: figures/Control.tex
\begin{tikzpicture}[
    scale=0.85,
    transform shape,
    >=latex,
    line width=0.7pt,
    font=\small,
    block/.style={
        draw,
        rectangle,
        minimum width=1.35cm,
        minimum height=0.75cm,
        align=center,
        inner sep=3pt
    },
    sum/.style={
        draw,
        circle,
        minimum size=0.62cm,
        inner sep=0pt
    },
    junction/.style={
        circle,
        fill,
        inner sep=1.3pt
    }
]

% ==================================================
% BACKGROUND REGIONS
% ==================================================

\fill[green!15,rounded corners=4pt]
    (-0.2,-5.25) rectangle (8.06,1.65);

\fill[rounded corners=4pt, purple!15]
    (8.15,-5.05) rectangle (12.65,1.65);

\fill[rounded corners=4pt, green!15]
    (12.85,-5.25) rectangle (21.05,1.65);

% ==================================================
% REGION TITLES
% ==================================================

\node[font=\footnotesize]
    at (3.9,1.42)
    {DC-link Voltage Control Loop};

\node[font=\footnotesize,align=center]
    at (10.4,1.22)
    {Phase and Amplitude\\Current Reference Compensation};

\node[font=\footnotesize]
    at (17.0,1.42)
    {Current Control Loop};

\node[font=\footnotesize]
    at (3.9,-2.8)
    {Grid Voltage Amplitude Compensation};

\node[font=\footnotesize]
    at (17.0,-2.8)
    {Grid-voltage Feedforward};

% ==================================================
% DC-LINK VOLTAGE ERROR
% ==================================================

\node (Vref) at (-0.85,0)
    {$V_{\mathrm{DC,ref}}$};

\node[sum] (sumV) at (0.65,0) {};

\node[font=\scriptsize] at (0.48,0) {$+$};
\node[font=\scriptsize] at (0.65,-0.17) {$-$};

\draw[->] (Vref.east) -- (sumV.west);

\node (Vdc) at (0.65,-2.05)
    {$v_{\mathrm{DC}}$};

\draw[->] (Vdc.north) -- (sumV.south);

% ==================================================
% NEGATIVE GAIN - RIGHT-POINTING TRIANGLE
% ==================================================

\draw
    (1.35,-0.38) --
    (1.35,0.38) --
    (2.25,0) -- cycle;

\node[font=\scriptsize] at (1.65,0)
    {$-1$};

\draw[->] (sumV.east) -- (1.35,0);

\coordinate (Vsplit) at (2.85,0);

\draw (2.25,0) -- (Vsplit);

\node[junction] at (Vsplit) {};

% ==================================================
% VOLTAGE PI - PROPORTIONAL PATH
% ==================================================

\draw
    (3.55,0.37) --
    (3.55,1.13) --
    (4.45,0.75) -- cycle;

\node[font=\scriptsize] at (3.85,0.75)
    {$k_{p,V}$};

\draw[->]
    (Vsplit) |- (3.55,0.75);

% ==================================================
% VOLTAGE PI - INTEGRAL PATH
% ==================================================

\draw
    (3.55,-1.13) --
    (3.55,-0.37) --
    (4.45,-0.75) -- cycle;

\node[font=\scriptsize] at (3.85,-0.75)
    {$k_{i,V}$};

\draw[->]
    (Vsplit) |- (3.55,-0.75);

\node[block,minimum width=0.8cm]
    (intV) at (5.35,-0.75)
    {$\displaystyle\int$};

\draw[->] (4.45,-0.75) -- (intV.west);

% ==================================================
% VOLTAGE PI SUMMATION
% ==================================================

\node[sum] (sumPIv) at (6.55,0) {};

\node[font=\scriptsize] at (6.55,0.16) {$+$};
\node[font=\scriptsize] at (6.55,-0.16) {$+$};

\draw[->]
    (4.45,0.75) -| (sumPIv.north);

\draw[->]
    (intV.east) -| (sumPIv.south);

% ==================================================
% AMPLITUDE COMPENSATION SUMMATION
% ==================================================

\node[sum] (sumA) at (7.75,0) {};

\node[font=\scriptsize] at (7.58,0) {$+$};
\node[font=\scriptsize] at (7.75,-0.17) {$+$};

\draw[->] (sumPIv.east) -- (sumA.west);

% ==================================================
% RMS GRID VOLTAGE COMPENSATION
% ==================================================

\node (vg) at (-0.85,-3.65)
    {$v_g$};

\node[block,minimum width=1.0cm]
    (RMS) at (0.65,-3.65)
    {RMS};

\draw[->] (vg.east) -- (RMS.west);

\node[
    block,
    minimum width=1.75cm,
    minimum height=1.05cm,
    font=\scriptsize
]
    (LPF) at (2.65,-3.65)
    {LPF\\
     $f_n=1.5\,\mathrm{Hz}$\\
     $\zeta=0.707$};

\draw[->] (RMS.east) -- (LPF.west);

% ==================================================
% DISCRETE DIFFERENCE
% ==================================================

\coordinate (RMSsplit) at (4.0,-3.65);

\draw (LPF.east) -- (RMSsplit);

\node[junction] at (RMSsplit) {};

\node[sum] (sumRMS) at (5.7,-3.65) {};

\node[font=\scriptsize] at (5.53,-3.65) {$+$};
\node[font=\scriptsize] at (5.7,-3.82) {$-$};

\draw[->]
    (RMSsplit) --
    node[above,font=\scriptsize] {$V_f[k]$}
    (sumRMS.west);

\node[block,minimum width=0.95cm]
    (delay) at (4.7,-4.65)
    {$z^{-1}$};

\draw[->]
    (RMSsplit) |- (delay.west);

\draw[->]
    (delay.east) -| (sumRMS.south);

% ==================================================
% RMS COMPENSATION GAIN
% ==================================================

\draw
    (6.45,-4.03) --
    (6.45,-3.27) --
    (7.35,-3.65) -- cycle;

\node[font=\tiny] at (6.75,-3.65)
    {$0.421$};

\draw[->]
    (sumRMS.east) -- (6.45,-3.65);

\draw[->]
    (7.35,-3.65) -| (sumA.south);

% ==================================================
% CURRENT REFERENCE GENERATION
% ==================================================

\node[sum] (mult) at (9.05,0)
    {$\times$};

\draw[->]
    (sumA.east) --
    node[above,font=\scriptsize] {$I_p^{*}$}
    (mult.west);

\node (thetaStar) at (9.05,-4.65)
    {$\theta^{*}=\theta+\delta$};

\node[block] (sinRef) at (9.05,-3.65)
    {$\sin(\theta^{*})$};

\draw[->]
    (thetaStar.north) -- (sinRef.south);

\draw[->]
    (sinRef.north) -- (mult.south);

% ==================================================
% COSINE COMPENSATION
% ==================================================

\node[
    block,
    minimum width=1.55cm,
    minimum height=0.9cm
]
    (cosComp) at (11.1,0)
    {$\displaystyle\frac{1}{\cos(\delta)}$};

\draw[->] (mult.east) -- (cosComp.west);

% ==================================================
% CURRENT CONTROL ERROR
% ==================================================

\node[sum] (sumI) at (13.35,0) {};

\node[font=\scriptsize] at (13.18,0) {$+$};
\node[font=\scriptsize] at (13.35,-0.17) {$-$};

\draw[->]
    (cosComp.east) --
    node[above,font=\scriptsize] {$i_2^{*}$}
    (sumI.west);

\node (i2) at (13.35,-2.05)
    {$i_2$};

\draw[->] (i2.north) -- (sumI.south);

% ==================================================
% CURRENT PI CONTROLLER INPUT
% ==================================================

\coordinate (Isplit) at (14.45,0);

\draw (sumI.east) -- (Isplit);

\node[junction] at (Isplit) {};

% ==================================================
% CURRENT PI - PROPORTIONAL PATH
% ==================================================

\draw
    (15.15,0.37) --
    (15.15,1.13) --
    (16.05,0.75) -- cycle;

\node[font=\scriptsize] at (15.45,0.75)
    {$k_{p,I}$};

\draw[->]
    (Isplit) |- (15.15,0.75);

% ==================================================
% CURRENT PI - INTEGRAL PATH
% ==================================================

\draw
    (15.15,-1.13) --
    (15.15,-0.37) --
    (16.05,-0.75) -- cycle;

\node[font=\scriptsize] at (15.45,-0.75)
    {$k_{i,I}$};

\draw[->]
    (Isplit) |- (15.15,-0.75);

\node[block,minimum width=0.8cm]
    (intI) at (16.95,-0.75)
    {$\displaystyle\int$};

\draw[->] (16.05,-0.75) -- (intI.west);

% ==================================================
% CURRENT PI SUMMATION
% ==================================================

\node[sum] (sumPIi) at (18.15,0) {};

\node[font=\scriptsize] at (18.15,0.16) {$+$};
\node[font=\scriptsize] at (18.15,-0.16) {$+$};

\draw[->]
    (16.05,0.75) -| (sumPIi.north);

\draw[->]
    (intI.east) -| (sumPIi.south);

% ==================================================
% GRID VOLTAGE FEEDFORWARD
% ==================================================

\node (theta) at (13.65,-3.85)
    {$\theta$};

\node[block] (sinFF) at (15.35,-3.85)
    {$\sin(\theta)$};

\draw[->] (theta.east) -- (sinFF.west);

\node[
    block,
    minimum width=2.0cm,
    minimum height=1.0cm
]
    (gainFF) at (18.15,-3.85)
    {$\displaystyle
      \frac{V_{\mathrm{p}}}
           {V_{\mathrm{DC,ref}}}$};

\draw[->] (sinFF.east) -- (gainFF.west);

% ==================================================
% FEEDFORWARD SUMMATION
% ==================================================

\node[sum] (sumFF) at (20.55,0) {};

\node[font=\scriptsize] at (20.38,0) {$+$};
\node[font=\scriptsize] at (20.55,-0.17) {$+$};

\draw[->]
    (sumPIi.east) --
    node[above,font=\scriptsize] {$u_i$}
    (sumFF.west);

\draw[->]
    (gainFF.east) --
    node[above,font=\scriptsize] {$m_{\mathrm{ff}}$}
    (20.55,-3.85) --
    (sumFF.south);

% ==================================================
% PWM MODULATOR
% ==================================================

% ==================================================
% INVERTER AND LCL FILTER
% ==================================================

  \draw[->] (sumFF.east) -- (21.5,0);
  \node[node font=\scriptsize] at (21.17,0.18) {\textit{m}};
\end{tikzpicture}

%% file: sections/3_analysis.tex
\section{Mathematical Modeling, Control Design, and Operating-Point Analysis}
\label{sec:operating_analysis}

\subsection{Grid-Following Inverter Control Architecture}

The complete grid-following inverter control architecture is illustrated in Fig.~\ref{fig:control_strategy}. The control system comprises three main stages: DC-link voltage regulation, angular and amplitude compensation of the current reference, and current regulation with grid-voltage feedforward.

\textit{1) DC-Link Voltage Regulation:} The outer voltage control loop regulates the DC-link voltage through a PI controller, generating the active current amplitude reference. An additional grid-voltage amplitude compensation mechanism processes the measured RMS grid voltage through a low-pass filter and adjusts the reference according to grid-voltage variations. The resulting signal, denoted by $I_p^*$, establishes the active current amplitude required for power injection.

\textit{2) Angular and Amplitude Compensation:} The angular compensation mechanism modifies the phase of the current reference according to \eqref{eq:corrected_angle}, while the amplitude correction in \eqref{eq:current_reference} preserves the commanded active current component, provided that the converter operates without current saturation and $\cos\delta$ remains positive.

\textit{3) Current Regulation and Grid-Voltage Feedforward:} The compensated current reference $i_2^*$ is tracked by a PI controller using the measured grid-side filter current $i_2$. The controller output is combined with a grid-voltage feedforward term before pulse-width modulation (PWM). Unlike the current reference, which uses the corrected angle $\theta^*=\theta+\delta$, the feedforward signal is generated using the original PLL angle $\theta$, as illustrated in Fig.~\ref{fig:control_strategy}. The feedforward modulation component is given by
\begin{align}\label{eq:grid_feedforward}
    m_{\mathrm{ff}}(t)&=\frac{V_p}{V_{\mathrm{DC,ref}}}\sin\theta(t),
\end{align}

\noindent where $V_p$ is the peak amplitude of the grid voltage and $V_{\mathrm{DC,ref}}$ is the DC-link reference voltage used for modulation normalization.

\subsection{Fundamental Active and Reactive Power Relationships}

The power processed by a single-phase grid-following inverter depends on the magnitude and phase of the current injected by the inverter at the PCC. In the proposed strategy, the angular correction $\delta$ is obtained from the combined feedforward and reactive power feedback controller, and the current reference is synthesized according to \eqref{eq:current_reference}. Assuming ideal current tracking, grid synchronization ($\theta=\omega t$), and negligible filter capacitor current at the fundamental frequency, the grid voltage and the injected current are
\begin{align}
    v_g(t) &= V_p\sin(\theta),\label{eq:v_inv}
\end{align}
\begin{align}
    i_{\mathrm{2}}(t) &= I_p\sin(\theta +\delta), \label{eq:i_inv}
\end{align}

\noindent where $I_p$ is the peak current. With the reactive power sign convention adopted in Section~\ref{sec:system}, the fundamental active and reactive powers delivered by the inverter are
\begin{align}
    P_{\mathrm{inv}} &= \frac{V_pI_p}{2}\cos(\delta), \label{eq:p_inv}
\end{align}

\begin{align}    
    Q_{\mathrm{inv}} &= -\frac{V_pI_p}{2}\sin(\delta) \label{eq:q_inv}.
\end{align}

Consequently, the apparent power and the required current amplitude can be expressed as
\begin{align}\label{eq:apparent_power}
    S_{\mathrm{inv}} &= \sqrt{P_{\mathrm{inv}}^2+Q_{\mathrm{inv}}^2},\\
    I_p &= \frac{2}{V_p}\sqrt{P_{\mathrm{inv}}^2+Q_{\mathrm{inv}}^2}.
\end{align}

These relationships demonstrate that, for a fixed active power and grid voltage, reactive power compensation requires a larger inverter current magnitude. This behavior was previously examined in \cite{arruda2025} and is consistent with the current and semiconductor loading considerations discussed in \cite{murray2010}. Dividing \eqref{eq:q_inv} by \eqref{eq:p_inv} eliminates the current amplitude and yields
\begin{align}\label{eq:ideal_delta_q}
    Q_{\mathrm{inv}} &\approx -P_{\mathrm{inv}}\tan(\delta),
\end{align}

Equation~\eqref{eq:ideal_delta_q} is an ideal current-tracking benchmark rather than a complete model of the implemented inverter. In the simulated converter, the relationship between the commanded angular correction and the measured reactive power is affected by the current-control behavior, output filter, and operating constraints.

\subsection{Small-Signal Modeling}
\label{sec:small_signal_model}

To investigate the coupling between active power, reactive power, and angular displacement, the nonlinear power relationship established in \eqref{eq:ideal_delta_q} is linearized around a steady-state operating point $(P,Q,\delta)$, where $P$ and $Q$ denote the steady-state active and reactive powers delivered by the inverter, respectively. Introducing the small-signal perturbations $p'$, $q'$, and $\delta'$ yields
\begin{align}\label{eq:small_signal_perturbation}
    Q+q'&=-(P+p')\tan(\delta+\delta').
\end{align}

Applying the tangent addition identity,
\begin{align}\label{eq:small_signal_tangent}
    Q+q'&=-(P+p')\frac{\tan\delta+\tan\delta'}{1-\tan\delta\tan\delta'}.
\end{align}

For sufficiently small angular perturbations, $\tan\delta'\approx\delta'$. Furthermore, applying the first-order approximation $(1-x)^{-1}\approx 1+x$ yields
\begin{align}
    Q+q'&\approx-(P+p')(\tan\delta+\delta') \nonumber\\
    &\quad\times(1+\delta'\tan\delta).
\end{align}

Neglecting second-order perturbation terms and using the trigonometric identity $1+\tan^2\delta=\sec^2\delta$, the expression becomes
\begin{align}
    Q+q'&\approx-P\tan\delta-p'\tan\delta \nonumber\\
    &\quad-P\sec^2\delta\,\delta'.
\end{align}

Subtracting the steady-state relationship $Q=-P\tan\delta$ results in the small-signal model
\begin{align}\label{eq:small_signal_model}
    q'&=-\tan\delta\,p'-\frac{P}{\cos^2\delta}\delta'.
\end{align}

Applying the Laplace transform,
\begin{align}\label{eq:small_signal_laplace}
    q'(s)&=-\tan\delta\,p'(s)-\frac{P}{\cos^2\delta}\delta'(s).
\end{align}

The resulting model establishes two distinct relationships. The first represents the sensitivity of reactive power to active power variations at a constant angular displacement, given by
\begin{align}\label{eq:transfer_function_QP}
    G_{QP}(s)&=\left.\frac{q'(s)}{p'(s)}\right|_{\delta'=0}\nonumber\\
    &=-\tan\delta=\frac{Q}{P}.
\end{align}

The second represents the sensitivity of reactive power to angular displacement at constant active power, expressed as
\begin{align}\label{eq:transfer_function_Qdelta}
    G_{Q\delta}(s)&=\left.\frac{q'(s)}{\delta'(s)}\right|_{p'=0}\nonumber\\
    &=-\frac{P}{\cos^2\delta}=-\frac{P^2+Q^2}{P}.
\end{align}

These expressions establish the operating-point dependence of the reactive power sensitivities for nonzero active power and provide the static plant gains required for the reactive power controller design.

\subsection{Reactive Power Controller Design}
\label{sec:reactive_power_controller_design}

Based on the small-signal model developed in Section III-C, the reactive power controller is designed considering the operating-point dependence of the angular sensitivity. At constant active power, the magnitude of the static plant gain is expressed as
\begin{align}
    K_Q &= \frac{P}{\cos^2\delta}
    = \frac{P^2+Q^2}{P}.
    \label{eq:reactive_power_plant_gain}
\end{align}

\noindent Assuming that the bandwidth of the inner current control loop is sufficiently higher than that of the reactive power control loop, ideal current tracking is considered within the frequency range of interest. The reactive power measurement dynamics are approximated by a moving-average transfer function over one fundamental grid period, given by
\begin{align}
    H_Q(s) &= \frac{1-e^{-sT_g}}{sT_g},
    \label{eq:reactive_power_measurement}
\end{align}

\noindent where $T_g=1/f_g$ denotes the fundamental grid period. Accordingly, the reduced dynamic model relating angular displacement to the measured reactive power is expressed as
\begin{align}
    G_{Q\delta,\mathrm{dyn}}(s)
    &= -K_Q H_Q(s).
    \label{eq:reactive_power_dynamic_plant}
\end{align}

\noindent Considering the ideal PI structure and the sign inversion introduced in the angular compensation mechanism, the open-loop transfer function of the reactive power feedback loop is given by
\begin{align}
    L_Q(s) &= K_Q k_{p,Q}
    \left(1+\frac{k_{i,Q}}{s}\right)H_Q(s).
    \label{eq:reactive_power_open_loop}
\end{align}

\noindent To establish a systematic design procedure, the normalized proportional gain is defined as
\begin{align}
    \alpha &= K_Q k_{p,Q}.
    \label{eq:normalized_reactive_gain}
\end{align}

\noindent Consequently, the proportional gain can be determined from
\begin{align}
    k_{p,Q} &= \alpha\frac{P}{P^2+Q^2}.
    \label{eq:reactive_proportional_gain}
\end{align}

\noindent For a prescribed crossover angular frequency $\omega_{c,Q}=2\pi f_{c,Q}$, the unity-gain condition is expressed as
\begin{align}
    \left|L_Q(j\omega_{c,Q})\right| &= 1.
    \label{eq:reactive_crossover_condition}
\end{align}

\noindent Substituting \eqref{eq:reactive_power_open_loop} into \eqref{eq:reactive_crossover_condition} and isolating the inverse integral time constant yields
\begin{align}
    k_{i,Q} &= \omega_{c,Q}
    \sqrt{
        \frac{1}
        {\alpha^2|H_Q(j\omega_{c,Q})|^2}
        -1
    }.
    \label{eq:reactive_integral_gain}
\end{align}

\noindent A real and positive inverse integral time constant requires
\begin{align}
    0 < \alpha |H_Q(j\omega_{c,Q})| < 1.
    \label{eq:reactive_gain_constraint}
\end{align}

\noindent The corresponding phase margin is determined by
\begin{align}
    \mathrm{PM}_Q &=
    180^\circ+\angle L_Q(j\omega_{c,Q}).
    \label{eq:reactive_phase_margin}
\end{align}

The resulting design expressions establish a relationship between the reactive power controller gains, the operating point, and the desired frequency response. The algebraic feedforward term provides the initial angular correction, while the PI controller compensates for deviations from the ideal active-reactive power relationship. Since the angular sensitivity depends on the operating point, the controller performance must be evaluated under different active and reactive power conditions. The proposed design procedure relies on a reduced dynamic model that neglects interactions with the DC-link voltage control loop.

Considering the combined feedforward and feedback angular compensation and assuming constant active power, the closed-loop transfer function relating the reactive power reference to the measured reactive power is expressed as

\begin{equation}
    T_Q(s) =
    \frac{H_Q(s)\left[1+K_Q C_Q(s)\right]}
    {1+K_Q C_Q(s)H_Q(s)},
    \label{eq:closed_loop_reactive_power}
\end{equation}

\noindent where $C_Q(s)=k_{p,Q}(1+k_{i,Q}/s)$ represents the reactive power PI controller. This transfer function accounts for both the algebraic feedforward and feedback contributions and is used to evaluate the dynamic response of the reduced analytical model.

\subsection{DC-Link Voltage Ripple and Capacitor Sizing}

Reactive power compensation affects the low-frequency energy balance of single-phase inverters. From (18) and (19), the instantaneous AC power is expressed as

\begin{equation}
    p_{ac}(t) = P_{\mathrm{inv}} - S_{\mathrm{inv}}\cos(2\omega t+\delta).
    \label{eq:instantaneous_power}
\end{equation}

The oscillating component at twice the grid frequency has an amplitude equal to the apparent power. Assuming negligible converter losses and filter reactive power, approximately constant DC input power, and a DC-link voltage control bandwidth well below $2\omega$, the peak voltage ripple can be approximated by \cite{murray2010,vujacic2017}

\begin{equation}
    \Delta V_{\mathrm{DC,pk}} \approx
    \frac{\sqrt{P_{\mathrm{inv}}^2+Q_{\mathrm{inv}}^2}}
    {2\omega C_1 V_{\mathrm{DC,ref}}}.
    \label{eq:dc_link_ripple}
\end{equation}

Consequently, the minimum DC-link capacitance for a prescribed peak voltage ripple is

\begin{equation}
    C_{1,\min} \approx
    \frac{\sqrt{P_{\mathrm{inv}}^2+Q_{\mathrm{inv}}^2}}
    {2\omega V_{\mathrm{DC,ref}}\Delta V_{\mathrm{DC,pk}}}.
    \label{eq:minimum_capacitance}
\end{equation}

These relationships establish the electrical requirements associated with reactive power compensation and provide the analytical basis for evaluating the DC-link voltage ripple under different operating conditions.

%% file: sections/4_results.tex
\section{Results and Discussion}\label{sec:results}

The electrical parameters and controller settings adopted in the numerical simulations are provided in Table~\ref{tab:system_parameters}.

\begin{table}[!hb]
    \centering
    \caption{Electrical parameters and controller settings}.
    \vspace{0pt}
    \label{tab:system_parameters}
    \footnotesize
    \renewcommand{\arraystretch}{1.10}
    \setlength{\tabcolsep}{3pt}

    \begin{tabular}{@{}
        p{0.49\columnwidth}
        p{0.23\columnwidth}
        p{0.17\columnwidth}
        @{}}
        \hline
        \textbf{Parameter} &
        \textbf{Symbol} &
        \textbf{Value} \\
        \hline

        Inverter design power
        & $P_o$ & 3012 W \\

        Inverter rated apparent power
        & $S_{\mathrm{rated}}$ & 5 kVA \\

        Grid RMS voltage
        & $V_{g,\mathrm{rms}}$ & 220 V \\

        Grid frequency
        & $f_g$ & 60 Hz \\

        DC-link reference voltage
        & $V_{\mathrm{DC,ref}}$ & 400 V \\

        Inverter switching frequency
        & $f_{\mathrm{sw}}$ & 60 kHz \\

        DC-link capacitance
        & $C_1$ & 4.993 mF \\

        Design DC-link ripple (peak-to-peak)
        ($P_o$, $Q_{\mathrm{inv}}=0$)
        & $\frac{\Delta V_{\mathrm{DC,pp}}}
        {V_{\mathrm{DC,ref}}}$ & 1\% \\

        \hline

        Inverter-side inductance
        & $L_1$ & 143.466 $\mu$H \\

        Grid-side inductance
        & $L_2$ & 143.466 $\mu$H \\

        Filter capacitance
        & $C_f$ & 9.809 $\mu$F \\

        Damping capacitance
        & $C_d$ & 9.809 $\mu$F \\

        Damping resistance
        & $R_d$ & 3.824 $\Omega$ \\

        Design resonance frequency
        & $f_{\mathrm{res}}$ & 6 kHz \\

        Design inductor current ripple
        & $\Delta I_L$ & 30\% \\

        \hline

        Current proportional gain
        & $k_{p,I}$ & 0.003706 \\

        Current integral gain
        & $k_{i,I}$ & 13.2415 \\

        DC-link proportional gain
        & $k_{p,V}$ & 0.419197 \\

        DC-link integral gain
        & $k_{i,V}$ & 9.124066 \\

        Reactive power proportional gain
        & $k_{p,Q}$ & 0.00016 \\

        Reactive power integral gain
        & $k_{i,Q}$ & 42.6 \\

        \hline

        Load resistance
        & $R_L$ & 10 $\Omega$ \\

        Load inductance
        & $L_L$ & 100 mH \\

        \hline
    \end{tabular}
\end{table}

Two operating scenarios are investigated to evaluate the proposed compensation strategy: active power variations under constant load demand (Step Power) and load variations under constant active power generation (Step Load). Both scenarios are divided into four operating regions:

\begin{itemize}
    \item \textbf{Region I ($0 \leq t < 0.5$~s):} Initial operating condition with the reactive power compensation disabled.
    \item \textbf{Region II ($0.5 \leq t < 1$~s):} Activation of the reactive power compensation under nominal operating conditions.
    \item \textbf{Region III ($1 \leq t < 2$~s):} First reduction in active power generation or increase in local load demand.
    \item \textbf{Region IV ($2 \leq t \leq 3$~s):} Second reduction in active power generation or restoration of the initial load demand.
\end{itemize}

In both scenarios, the initial active power generation and reactive power demand are approximately 3000~W and 1200~var, respectively.

% ==================================================
% DYNAMIC MODEL VALIDATION
% ==================================================

\subsection{Dynamic Model Validation}

\begin{figure}[bht]
    \centering
    \includegraphics[width=\columnwidth]{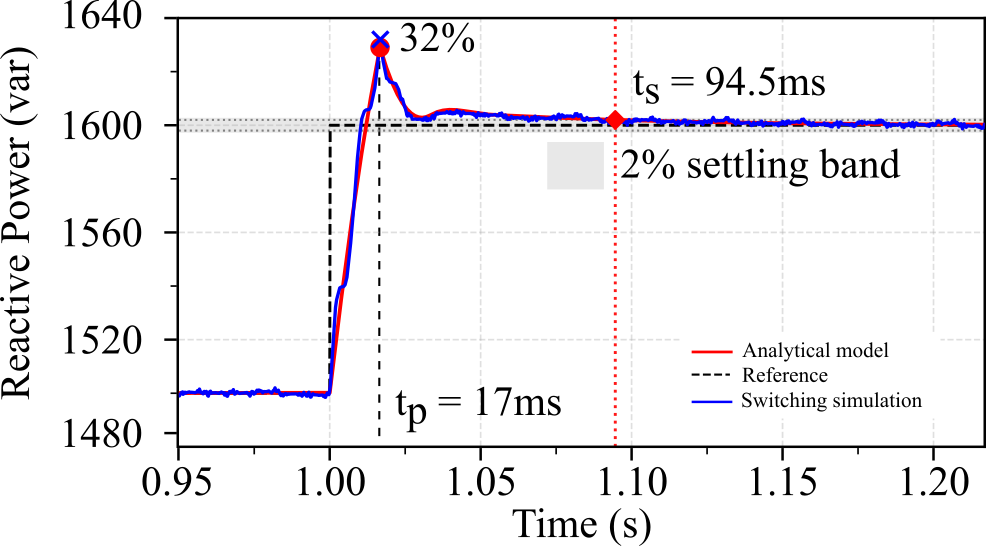}
    \par\vspace{-4pt}
    \caption{Dynamic model validation.}
    \label{fig:reactive_power_dynamic_validation}
\end{figure}

Figure~\ref{fig:reactive_power_dynamic_validation} compares the analytical response of the reduced small-signal model with the switching simulation for a reactive power reference step from 1500 to 1600~var. The switching simulation exhibits an overshoot of approximately 32\% and a peak time of 17~ms, whereas the analytical model presents a settling time of 94.5~ms, considering a tolerance band of 2\% of the applied step amplitude.

As demonstrated, the analytical model reproduces the dominant transient behavior of the switching simulation, supporting its applicability to reactive power controller design at the investigated operating point.

% ==================================================
% ACTIVE POWER VARIATIONS
% ==================================================

\subsection{Performance Under Active Power Variations}

\begin{figure}[!htb]
    \centering
    \includegraphics[width=\columnwidth]{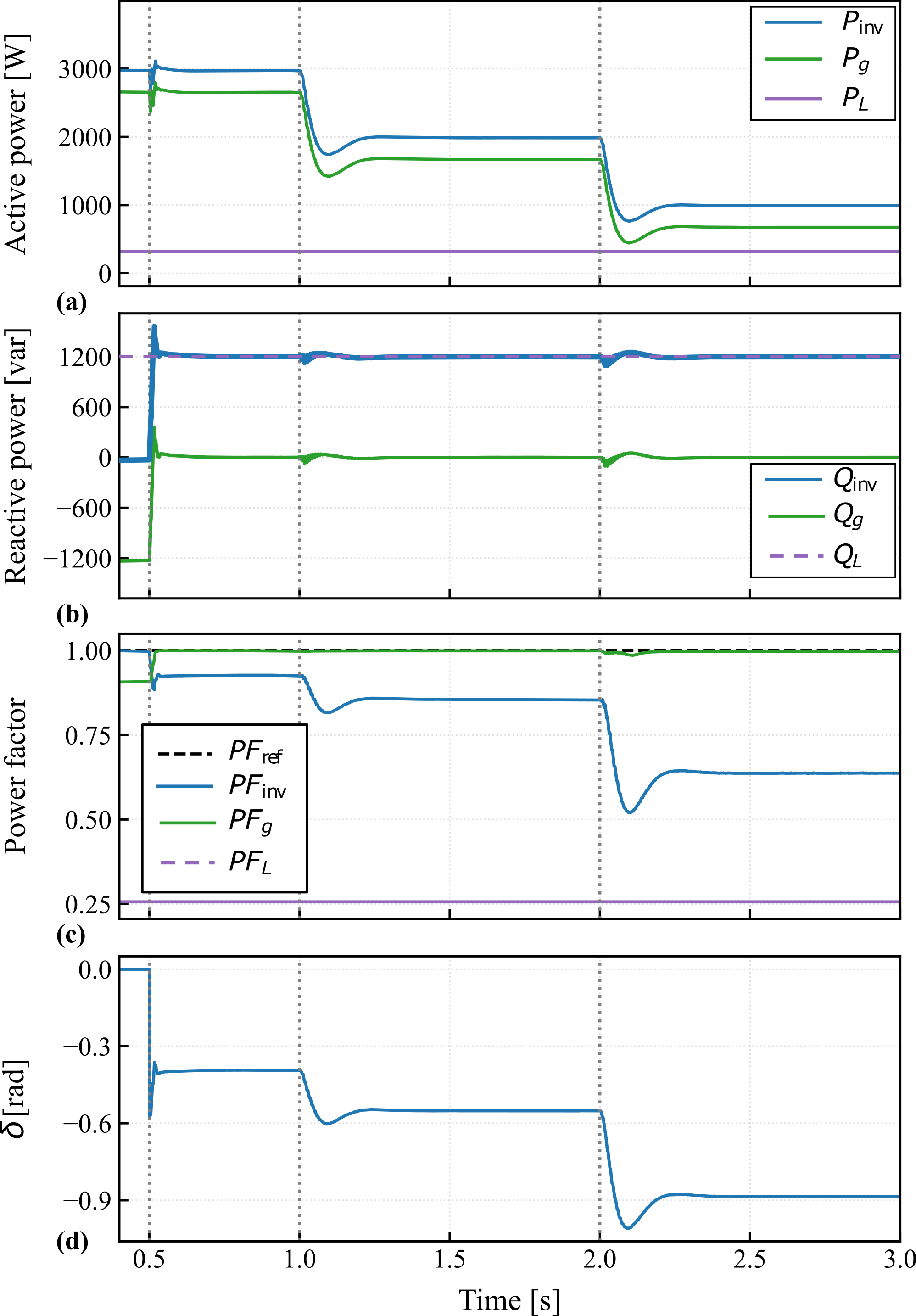}
    \par\vspace{-4pt}
    \caption{System performance under active power variations: (a) active power, (b) reactive power, (c) power factor, and (d) angular correction.}
    \label{fig:global_performance_step_power}
\end{figure}

Figure~\ref{fig:global_performance_step_power} presents the system performance under active power variations. In Region I, the inverter operates with a power factor close to unity, while the utility grid supplies the reactive power demanded by the local load. Following activation of the compensation strategy in Region II, the inverter supplies approximately 1200~var, reducing the reactive power exchanged with the grid to approximately zero.

In Regions III and IV, the active power delivered by the inverter is reduced to approximately 2000~W and 1000~W, respectively. These transitions introduce temporary deviations in reactive power, followed by the restoration of the compensation condition.

As the active power decreases, the magnitude of the angular correction increases to maintain the required reactive power injection, as shown in Fig.~\ref{fig:global_performance_step_power}(d). Consequently, the inverter power factor decreases, while the grid power factor remains close to unity in steady state.

% ==================================================
% LOAD VARIATIONS
% ==================================================

\subsection{Performance Under Load Variations}

\begin{figure}[!htb]
    \centering
    \includegraphics[width=\columnwidth]{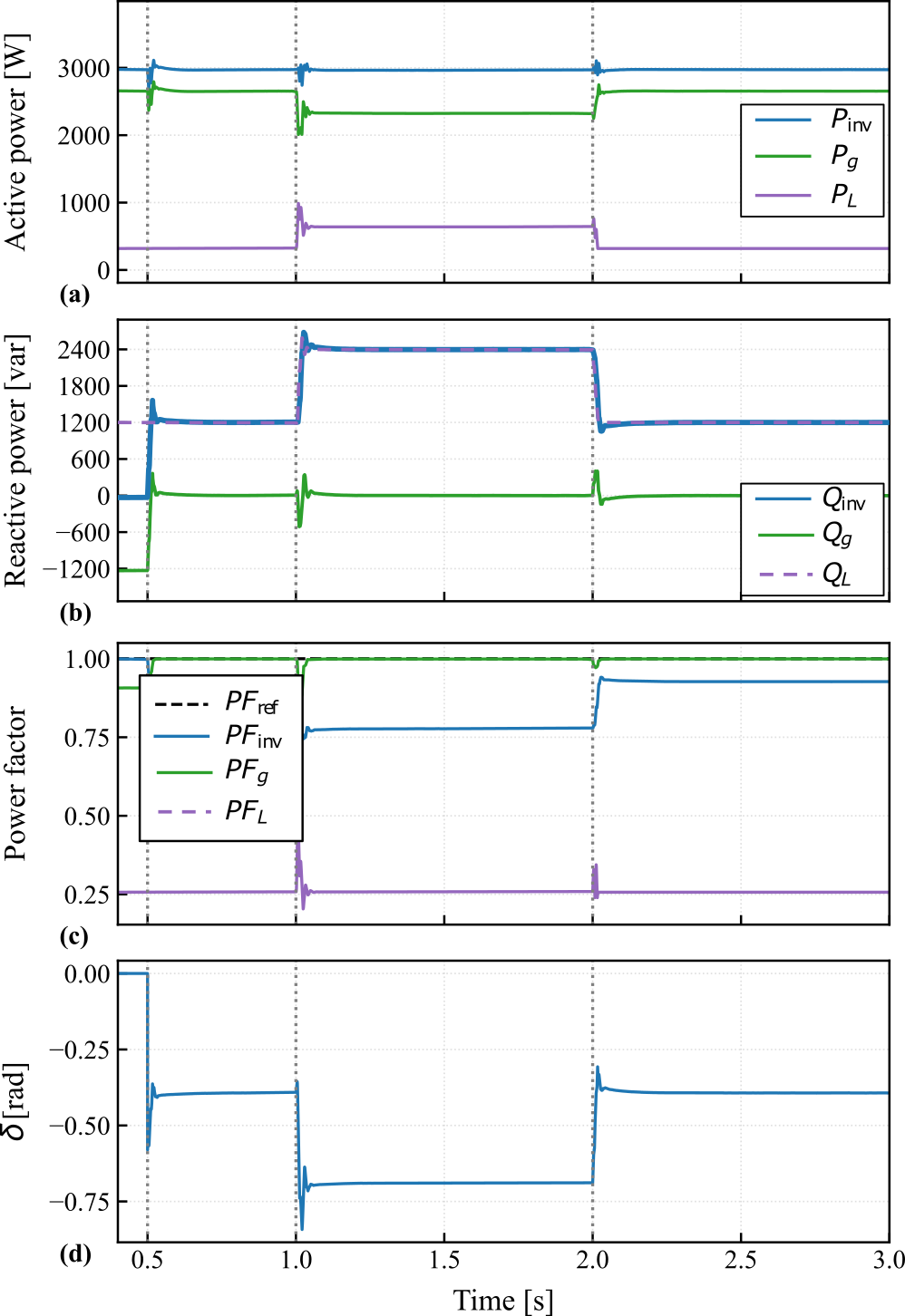}
    \par\vspace{-4pt}
    \caption{System performance under load variations: (a) active power, (b) reactive power, (c) power factor, and (d) angular correction.}
    \label{fig:global_performance_step_load}
\end{figure}

Figure~\ref{fig:global_performance_step_load} presents the complementary operating scenario, in which the active power generation remains approximately constant. Regions I and II reproduce the initial operating conditions and compensation activation investigated in the previous scenario.

In Region III, the local reactive power demand increases from approximately 1200 to 2400~var. Accordingly, the magnitude of the angular correction increases from approximately 0.39 to 0.69~rad, reducing the inverter power factor from approximately 0.93 to 0.78. Nevertheless, the grid power factor returns to approximately unity after the transient.

In Region IV, the additional load is disconnected, restoring the operating condition established in Region II.

Together, Figs.~\ref{fig:global_performance_step_power} and~\ref{fig:global_performance_step_load} demonstrate the ability of the proposed strategy to regulate reactive power injection under independent variations in active power generation and local load demand. The observed angular corrections are consistent with the nonlinear active-reactive power relationship derived in Section~III.

\begin{figure}[!b]
    \centering
    \includegraphics[width=\columnwidth]{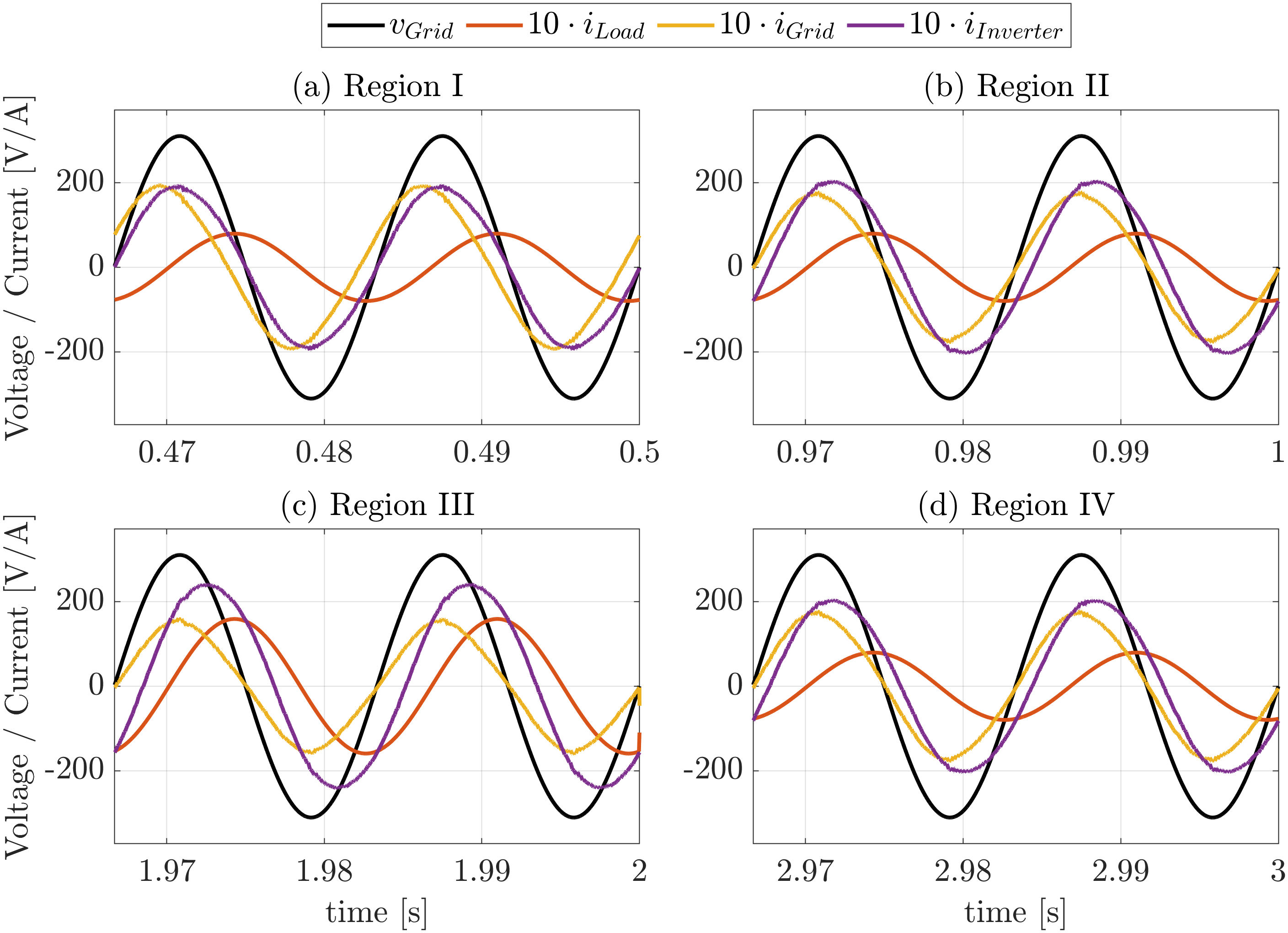}
    \par\vspace{-4pt}
    \caption{Steady-state voltage and current waveforms. Currents scaled by 10.}
    \label{fig:step_load_waveforms}
\end{figure}

\vspace{10mm}
Figure~\ref{fig:step_load_waveforms} illustrates the steady-state voltage and current waveforms across the four operating regions. In Region I, with compensation disabled, the inverter current is approximately in phase with the grid voltage, indicating that the inverter supplies predominantly active power, while the grid provides the reactive power demanded by the local load.

After activating the compensation strategy in Region II, the inverter current becomes phase-shifted to supply the load's reactive power. Consequently, the grid current becomes approximately in phase with the grid voltage and its magnitude decreases slightly, whereas the inverter current increases to account for its additional reactive power contribution.

In Region III, the increased local reactive power demand leads to a higher inverter current magnitude and a larger phase displacement, as presented in the figure. Finally, in Region IV, the additional load is disconnected, restoring the current waveforms observed in Region II.

\begin{figure}[!htb]
    \centering
    \includegraphics[width=\columnwidth]{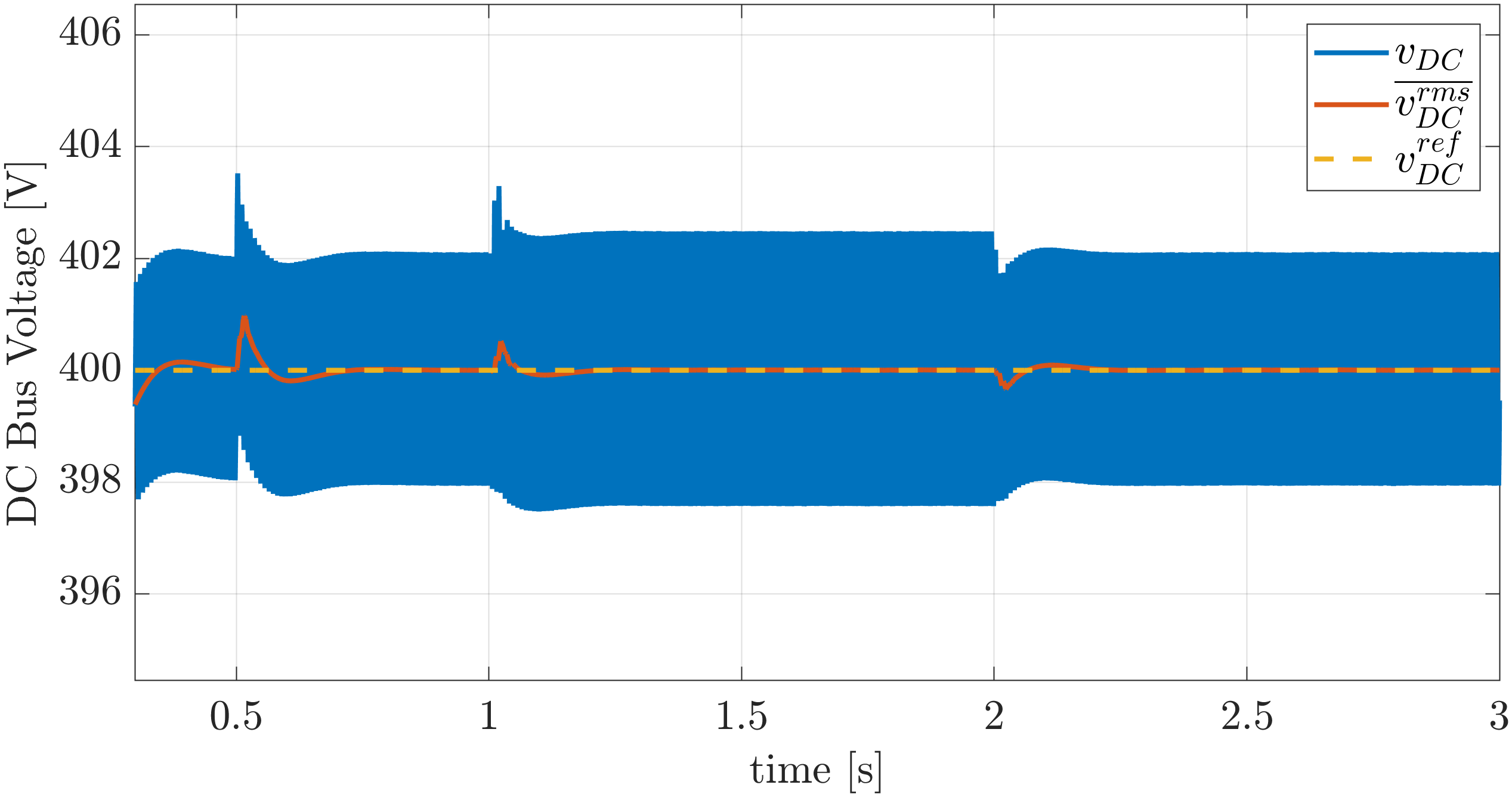}
    \par\vspace{-4pt}
    \caption{DC-link voltage response under load variations.}
    \label{fig:Vdc_Bus_Voltage_Plot}
\end{figure}

Figure~\ref{fig:Vdc_Bus_Voltage_Plot} presents the DC-link voltage response during the different operating regions. Following the activation of the compensation strategy and the subsequent increase in local reactive power demand, variations in the DC-link voltage ripple can be observed. These changes are associated with the increased apparent power processed by the inverter, as described by \eqref{eq:dc_link_ripple}. Nevertheless, the average DC-link voltage remains regulated around its reference value of 400~V, indicating that the voltage control loop maintains the desired operating point despite the changes in reactive power injection.

Table~\ref{tab:VDC_ripple_comparison} compares the analytical peak amplitudes obtained from \eqref{eq:dc_link_ripple} with the simulated 120~Hz DC-link voltage ripple across the four operating regions. The maximum absolute relative error of 3.082\% demonstrates good agreement between the analytical and simulated results.

\begin{table}[!htb]
    \centering
    \caption{DC-link voltage ripple validation.}
    \label{tab:VDC_ripple_comparison}
    \vspace{2pt}
    \begin{tabular}{cccc}
        \hline
        Region
        & \shortstack{Analytical \\ $\Delta V_{DC,pk}$ [V]}
        & \shortstack{Simulation \\ $\Delta V_{DC,pk}$ [V]}
        & \shortstack{Absolute relative \\ error [\%]} \\
        \hline
        I   & 1.9765 & 1.9820 & 0.278 \\
        II  & 2.1285 & 2.0835 & 2.114 \\
        III & 2.5310 & 2.4530 & 3.082 \\
        IV  & 2.1295 & 2.0820 & 2.231 \\
        \hline
    \end{tabular}
\end{table}
% ==================================================
% SEMICONDUCTOR ELECTRICAL STRESS
% ==================================================

\subsection{Semiconductor Electrical Stress}

\begin{table}[!htb]
    \centering
    \caption{Semiconductor electrical stress.}
    \vspace{2pt}
    \label{tab:semiconductor_stress}
    \footnotesize
    \setlength{\tabcolsep}{3pt}
    \begin{tabular}{ccccc}
        \hline
        & \multicolumn{2}{c}{$V_{\mathrm{pk}}$ [V]}
        & \multicolumn{2}{c}{$I_{\mathrm{pk}}$ [A]} \\
        \cline{2-5}
        Region & Step $P$ & Step $L$ & Step $P$ & Step $L$ \\
        \hline
        I   & 402.312 & 402.312 & 21.749 & 21.749 \\
        II  & 402.243 & 402.246 & 22.262 & 22.263 \\
        III & 401.573 & 402.606 & 16.347 & 25.567 \\
        IV  & 400.959 & 402.249 & 11.258 & 22.261 \\
        \hline
    \end{tabular}
\end{table}

Table~\ref{tab:semiconductor_stress} summarizes the peak semiconductor voltage and current obtained under steady-state conditions in each operating region for both investigated scenarios. The peak voltage remains approximately constant, ranging from 401 to 403~V, whereas the peak current varies with the operating point.

Under active power variations, the peak current decreases from 22.3 to 11.3~A between Regions II and IV. Conversely, under load variations, increasing the reactive power demand from 1.2 to 2.4~kvar while maintaining approximately constant active power generation increases the peak current from 22.3 to 25.6~A between Regions II and III, corresponding to an increase of approximately 14.8\%.

These results highlight the importance of accounting for reactive power compensation when determining semiconductor current ratings, even when active power generation remains unchanged.

\subsection{Comparison with Existing Methods}
\label{sec:comparison}

To further identify the contributions and limitations of the proposed compensation strategy, Tables~\ref{tab:qualitative_comparison} and \ref{tab:quantitative_comparison} provide qualitative and quantitative comparisons with representative approaches reported in the literature. The comparison considers the control architecture, angular compensation mechanism, analytical modeling, controller design methodology, and reported operating performance.

\begin{table}[!ht]
    \centering
    \caption{Qualitative comparison of reactive power control methods.}
    \label{tab:qualitative_comparison}

    \scriptsize
    \setlength{\tabcolsep}{1pt}
    \renewcommand{\arraystretch}{1.15}

    \begin{tabular*}{\columnwidth}{@{\extracolsep{\fill}}lclccccc@{}}
        \hline
        Author(s) & Year & Control basis & FF & FB & SSM & APD & Val. \\
        \hline
        Hassaine et al. \cite{hassaine2009}      & 2009 & Voltage phase      & $\times$     & $\times$ & $\times$     & $\times$     & S/E  \\
        Murray \cite{murray2010}                 & 2010 & Current phase/amp. & $\checkmark$ & $\times$ & $\times$     & $\times$     & S    \\
        Chang et al. \cite{chang2014}            & 2014 & Current phase/amp. & $\times$     & $Q$      & $\times$     & $\times$     & E    \\
        Deo et al. \cite{deo2015}                & 2015 & Load current       & $\times$     & $\times$ & $\times$     & $\times$     & S/E  \\
        Flota et al. \cite{flota2016}            & 2016 & $dq$ components    & $\times$     & $\times$ & $\times$     & $\times$     & S    \\
        Reveles et al. \cite{reveles2020}        & 2020 & $dq$ components    & $\times$     & $\times$ & $\times$     & $\times$     & S/E  \\
        Ahmad et al. \cite{ahmad2020}            & 2020 & Current phase/amp. & $\checkmark$ & $\times$ & $\times$     & $\times$     & S/E  \\
        Huang et al. \cite{huang2022}            & 2022 & $dq$ components    & $\times$     & Ind.     & $\times$     & $\times$     & S/RT \\
        Song and Lee \cite{song2022reactive}     & 2022 & $dq$ components    & $\times$     & $\times$ & $\times$     & $\times$     & S/E  \\
        Rashid et al. \cite{rashid2023}          & 2023 & PLL shift          & $\checkmark$ & $\times$ & $\times$     & $\times$     & S    \\
        Valedsaravi et al. \cite{valedsaravi2023}& 2023 & Current phase      & $\checkmark$ & $\times$ & $\times$     & $\times$     & S    \\
        Iqbal et al. \cite{iqbal2025}            & 2025 & Phase or amp.      & $\checkmark$ & PF       & $\times$     & $\times$     & S    \\
        Arruda et al. \cite{arruda2025}          & 2025 & Current phase      & $\times$     & PF       & $\times$     & $\times$     & S    \\
        Li and Ahmad \cite{li2026}               & 2026 & Current phase      & $\times$     & $Q$      & $\times$     & $\times$     & S    \\
        \hline
        \textbf{Proposed} & 2026 & \textbf{Current phase/amp.} &
        $\checkmark$ & $\boldsymbol{Q}$ &
        $\checkmark$ & $\checkmark$ & \textbf{S} \\
        \hline
    \end{tabular*}

    \vspace{2pt}
    \begin{minipage}{\columnwidth}
        \scriptsize
        Amp.: amplitude;
        FF: algebraic phase generation or angular feedforward;
        FB: angular feedback variable;
        SSM: angular small-signal model;
        APD: analytical angular PI design;
        Ind.: indirect feedback;
        S: simulation;
        E: experimental;
        RT: real-time simulation-based testing.
        $\checkmark$: presented;
        $\times$: not explicitly presented.
    \end{minipage}
\end{table}

Table~\ref{tab:qualitative_comparison} shows that algebraic angular feedforward and closed-loop angular compensation have been individually investigated in the literature. Although \cite{chang2014,li2026} employed reactive power feedback to adjust the current reference phase, neither study established an analytical design methodology for the angular reactive power controller based on operating-point-dependent sensitivities. The main distinction of the proposed approach lies in the integration of algebraic angular feedforward, reactive power feedback, and current amplitude compensation with a reduced small-signal model that explicitly incorporates reactive power measurement dynamics. This formulation enables the analytical determination of the PI controller parameters according to the operating point and desired frequency-domain specifications.

\begin{table}[!htb]
    \centering
    \caption{Quantitative comparison of reported operating performance.}
    \label{tab:quantitative_comparison}

    \scriptsize
    \setlength{\tabcolsep}{2pt}
    \renewcommand{\arraystretch}{1.15}

    \begin{tabular*}{\columnwidth}{@{\extracolsep{\fill}}lccccc@{}}
        \hline
        Author(s) &
        Year &
        \shortstack{$P$\\{[kW]}} &
        \shortstack{$Q$\\{[kvar]}} &
        PF &
        Val. \\
        \hline
        Hassaine et al. \cite{hassaine2009}       & 2009 & NR & NR & $>0.99$ & S \\
        Murray \cite{murray2010}                  & 2010 & $\approx0.4$ & $-0.4$--$0.4$ & NR & S \\
        Chang et al. \cite{chang2014}             & 2014 & $0.683\rightarrow0.663$ & $0\rightarrow0.605$ & NR & E \\
        Chang et al. \cite{chang2014}             & 2014 & $0.644\rightarrow0.478$ & $0.302$ & NR & E \\
        Deo et al. \cite{deo2015}                 & 2015 & $3.30$ & $0.88$ & $\approx1^{d}$ & E \\
        Flota et al. \cite{flota2016}             & 2016 & $\approx1.0$ & $0\rightarrow\approx1.2$ & $\approx1$ & S \\
        Reveles et al. \cite{reveles2020}         & 2020 & NR & NR & $0.99$ & S \\
        Ahmad et al. \cite{ahmad2020}             & 2020 & $\approx0.6$ & $\approx0.8$ & NR & S \\
        Huang et al. \cite{huang2022}             & 2022 & $0.670$ & $-0.323$ & $0.9^{*}$ & S \\
        Rashid et al. \cite{rashid2023}           & 2023 & $1.86$ & $1.743$ & $\approx1$ & S \\
        Valedsaravi et al. \cite{valedsaravi2023} & 2023 & $\approx10$--$10.6$ & $\approx3.1$--$4.1$ & NR & S \\
        Iqbal et al. \cite{iqbal2025}             & 2025 & $\approx0$ & NR & $\approx1$ & S \\
        Arruda et al. \cite{arruda2025}           & 2025 & $3.0$ & $1.2$ & $\approx1$ & S \\
        Li and Ahmad \cite{li2026}                & 2026 & $1.536$ & $0$ & $1.0^{*}$ & S \\
        Li and Ahmad \cite{li2026}                & 2026 & $3.072$ & $0$ & $\approx1^{*}$ & S \\
        \hline
        \textbf{Proposed} & 2026 &
        $\boldsymbol{3\rightarrow1}$ &
        $\boldsymbol{1.2}$ &
        $\boldsymbol{>0.997}$ &
        \textbf{S} \\
        \textbf{Proposed} & 2026 &
        $\boldsymbol{\approx3}$ &
        $\boldsymbol{1.2\rightarrow2.4}$ &
        $\boldsymbol{>0.997}$ &
        \textbf{S} \\
        \hline
    \end{tabular*}

    \vspace{2pt}
    \begin{minipage}{\columnwidth}
        \scriptsize
        NR: not reported or reliably determined;
        S: simulation;
        E: experimental;
        $^{*}$inverter-side PF;
        $^{d}$grid-side displacement PF magnitude.
        Valedsaravi et al. considered a three-phase system.
    \end{minipage}
\end{table}

Regarding the quantitative comparison presented in Table~\ref{tab:quantitative_comparison}, several existing approaches achieve power factors close to unity. In particular, \cite{chang2014} experimentally demonstrated reactive power regulation under independent active and reactive power variations. More recently, \cite{li2026} demonstrated unity power factor operation by suppressing the inherent reactive power injection of the inverter. In contrast, the proposed strategy maintained the grid-side PF above 0.997 while supplying the reactive power demanded by local loads under independent variations in active power generation and reactive power demand. Compared with the authors' previous work \cite{arruda2025}, the present investigation extends the operating conditions from a nominal compensation scenario to a broader range of active and reactive power combinations.

An additional advantage of the proposed analytical framework is the combined assessment of controller dynamics and converter electrical requirements. Under the investigated operating conditions, the analytical DC-link voltage ripple model presented a maximum absolute relative error of 3.1\%. Furthermore, increasing the reactive power demand from 1.2 to 2.4~kvar resulted in a 17.7\% increase in the DC-link voltage ripple amplitude and a 14.8\% increase in the peak semiconductor current. These results highlight the importance of considering reactive power compensation not only from a control perspective but also in the electrical design of the converter.

Despite these advantages, the quantitative results reported in the literature were obtained under different converter ratings, compensation objectives, and operating conditions, preventing a direct assessment of performance superiority. Furthermore, the proposed methodology has been evaluated through switching simulations, whereas several existing approaches have been experimentally validated. Experimental verification and the investigation of compensation capability under low active power generation remain necessary to establish the practical applicability of the proposed approach.

%% file: sections/5_conclusion.tex
\section{Conclusion}\label{sec:conclusion}

This paper investigated a PLL-based angular compensation strategy for power factor correction in single-phase grid-following photovoltaic inverters. The developed small-signal model characterizes the operating-point-dependent coupling between active power, reactive power, and angular displacement, establishing an analytical methodology for reactive power controller design. The agreement between the analytical and switching-model responses supports the applicability of the reduced model in predicting the dominant reactive power dynamics at the investigated design operating point.

The proposed compensation strategy maintained the steady-state grid power factor above 0.997 after compensation, despite reductions in active power generation from 3 to 1~kW and variations in reactive power demand from 1.2 to 2.4~kvar. These results demonstrate the ability of the controller to restore the reactive power compensation condition under independent variations in generation and load demand.

The analytical DC-link voltage ripple model agreed with the simulation results, with a maximum absolute relative error of approximately 3.1\% under load variations. The operating-point analysis further revealed the impact of reactive power compensation on the electrical requirements of the inverter. As the reactive power demand increased from 1.2 to 2.4~kvar under approximately constant active power generation, the DC-link voltage ripple amplitude increased by 17.7\% and the peak semiconductor current by 14.8\%, whereas the peak semiconductor voltage remained practically unchanged.

These findings highlight the importance of accounting for reactive power support in controller design, DC-link capacitor sizing, and semiconductor current ratings. The developed analytical framework provides a basis for evaluating the dynamic behavior and electrical requirements of angular reactive power compensation in grid-following photovoltaic inverters. Future work will address experimental validation and compensation capability under low active power generation.

%% file: sections/7_acknowledge.tex
\section*{Acknowledgment}

ChatGPT (OpenAI) was used as a supporting tool for reviewing the entire manuscript, including its text and mathematical equations, and for critically assessing the information provided by the authors to improve the clarity, consistency, and quality of academic writing. All scientific contributions, theoretical developments, methodologies, simulations, and original research results are the intellectual work of the research team. The authors retain full responsibility for the scientific content and integrity of the manuscript.

%% file: sections/6_biographies.tex
\section*{BIOGRAPHIES}

\begin{IEEEbiography}[{\includegraphics[width=1in,height=1.25in,clip,keepaspectratio]{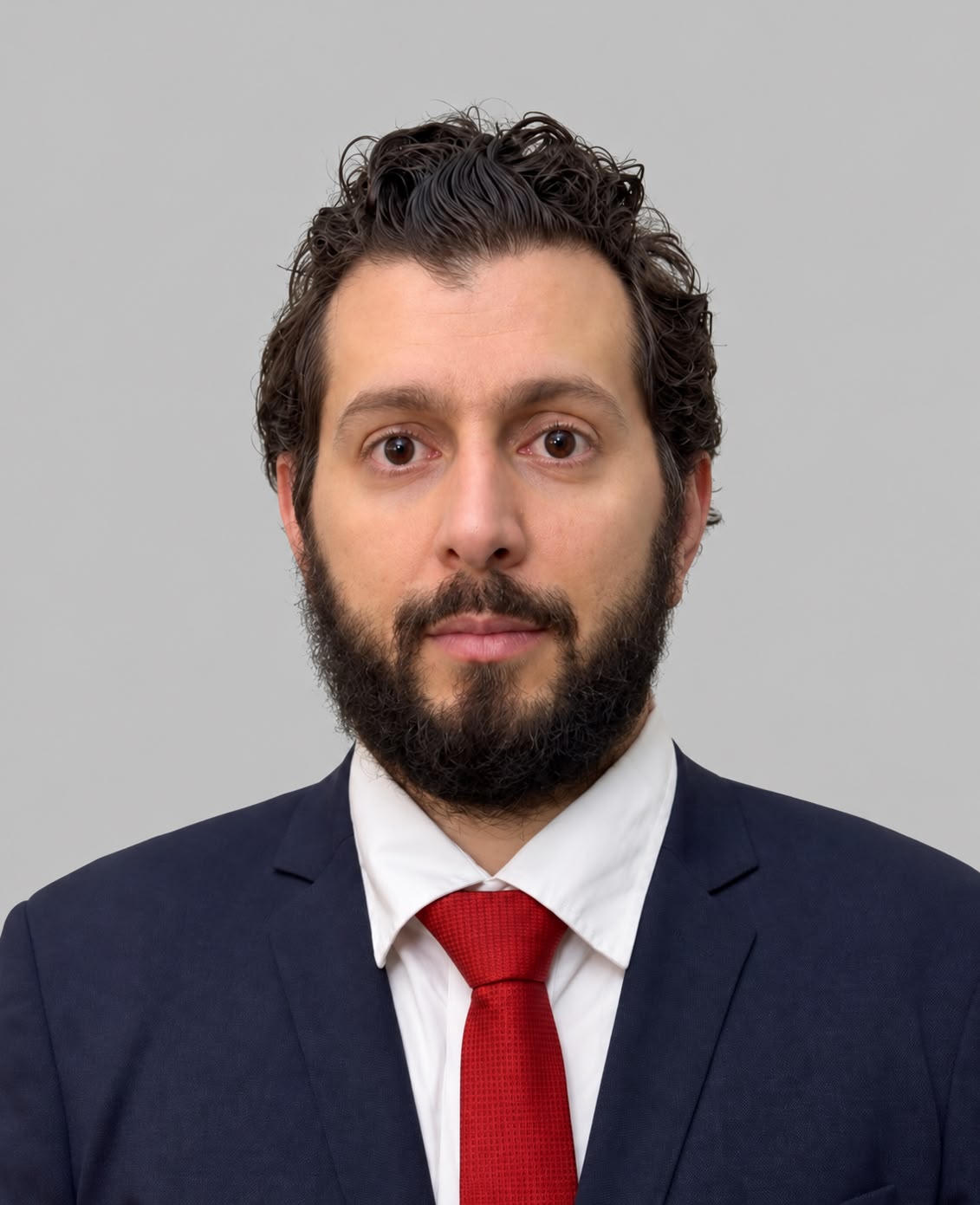}}]{Luiz Fernando Marquez Arruda}
was born in Goi\^ania, Brazil, in 1989. He received the B.Eng. degree in computer engineering from the Centro Universit\'ario de Goi\'as (UNI-ANHANGUERA), Goi\^ania, Brazil, in 2012, and the M.Sc. degree in electronic systems from the Federal University of Santa Catarina (UFSC), Joinville, Brazil, in 2021. He is currently pursuing the Ph.D. degree in electrical engineering at the Federal University of Santa Catarina (UFSC), Florian\'opolis, Brazil. His research interests include power electronics for renewable energy integration, grid-connected photovoltaic inverters, power factor correction, modeling and control of switching converters, and the cybersecurity of power electronic systems. He is a member of the Brazilian Power Electronics Society (SOBRAEP) and IEEE.
\end{IEEEbiography}

\begin{IEEEbiography}[{\includegraphics[width=1in,height=1.25in,clip,keepaspectratio]{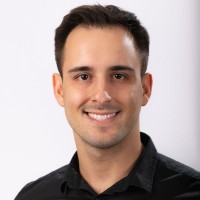}}]{Guilherme Beck Lemos} 
was born in Florianópolis, Brazil, in 2001. He received the B.Sc. degree in electrical engineering from the Federal University of Santa Catarina (UFSC), Florianópolis, Brazil. He is currently pursuing the M.Sc. degree in Dynamics of Renewables-based Power Systems (DREAM), an Erasmus Mundus Joint Master’s programme, at École Centrale de Nantes, France. His research interests include power electronics, renewable energy integration, grid-forming and grid-following converter control, and power system dynamics and stability.
\end{IEEEbiography}

\begin{IEEEbiography}[{\includegraphics[width=1in,height=1.25in,clip,keepaspectratio]{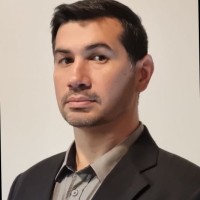}}]{Roberto Francisco Coelho}
was born in Florian\'opolis, Brazil, in 1982. He received the B.Sc., M.Sc., and Ph.D. degrees in electrical engineering from the Federal University of Santa Catarina (UFSC), Florian\'opolis, Brazil, in 2006, 2008, and 2013, respectively. In 2013, he was a Researcher with the Center for Sustainable Energy, CERTI Foundation. He is currently a Professor with the Department of Electrical and Electronics Engineering, UFSC, a permanent faculty member of the Graduate Program in Electrical Engineering (PPGEEL), and the Coordinator of the Undergraduate Program in Electrical Engineering. He is a member of the Board of the Brazilian Power Electronics Society (SOBRAEP), an Associate Editor of the Brazilian Journal of Power Electronics (Eletr\^onica de Pot\^encia), and an Associate Editor of Frontiers in Energy Research. His research interests include power converters and their control, maximum power point tracking, grid-connected systems, and distributed generation. He is a member of SOBRAEP and IEEE.
\end{IEEEbiography}

\begin{IEEEbiography}[{\includegraphics[width=1in,height=1.25in,clip,keepaspectratio]{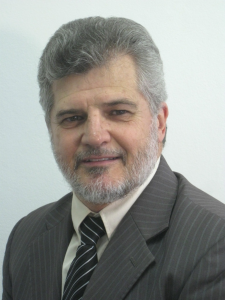}}]{Denizar Cruz Martins}
(Life Senior Member, IEEE) was born in S\~ao Paulo, Brazil, in 1955. He received the B.Sc. degree in electrical engineering and the M.Sc. degree in electrical engineering from the Federal University of Santa Catarina (UFSC), Florian\'opolis, Brazil, in 1978 and 1981, respectively, and the Ph.D. degree in electrical engineering from the Institut National Polytechnique de Toulouse, Toulouse, France, in 1986. He became a Full Professor at UFSC in 1993, served as Chair of the Department of Electrical Engineering from 2007 to 2011, and was Coordinator of the Graduate Program in Electrical Engineering. His research interests include dc--dc and dc--ac converters, power factor correction, power quality, photovoltaic energy processing, active distribution networks, simulation of static converters, and electrical drives. He is a member of IEEE, SOBRAEP, and the Brazilian Society of Automatics (SBA).
\end{IEEEbiography}